\documentclass[aps,prd,groupedaddress,nofootinbib,11pt]{revtex4-2}

\usepackage{dsfont}
\usepackage{natbib}
\usepackage{url}
\usepackage{color}
\usepackage{fullpage}
\usepackage[top=2cm, bottom=4.5cm, left=2.5cm, right=2.5cm]{geometry}
\usepackage{amsmath,amsthm,amsfonts,amssymb,amscd}
\usepackage{lastpage}
\usepackage{enumerate}
\usepackage[shortlabels]{enumitem}
\usepackage{fancyhdr}
\usepackage{mathrsfs}
\usepackage{xcolor}
\usepackage{listings}
\usepackage{dcolumn}
\usepackage{bm}
\usepackage{graphicx}
\usepackage{subcaption}
\usepackage{float}
\usepackage{hyperref}
\hypersetup{%
  colorlinks=true,
  linkcolor=blue,
  linkbordercolor={0 0 1}
}

\newcommand{\be}{\begin{equation}}
\newcommand{\ee}{\end{equation}}
\newcommand{\bea}{\begin{eqnarray}}
\newcommand{\eea}{\end{eqnarray}}
\newcommand{\nn}{\nonumber}

\newcommand{\pp}{p_{\phi}}

\newcommand{\lv}{\lambda_{v}}
\newcommand{\ls}{\lambda_{+}}
\newcommand{\lm}{\lambda_{-}}
\newcommand{\lp}{\lambda_{\phi}}

\renewcommand{\sp}{\sigma_{\phi}}

\begin{document}

\title{Polymer dynamics of a modified Bianchi-I universe with polymer matter}

\author{Aleena Zulfiqar}%
 \email{aleena.706@lums.edu.pk}
\affiliation{%
 Department of Mathematics, Syed Babar Ali School of Science and Engineering, Lahore University of Management Sciences, Lahore 54792, Pakistan
}%
\author{Syed Moeez Hassan}
 \email{syed\_hassan@lums.edu.pk}
 \affiliation{%
 Department of Physics, Syed Babar Ali School of Science and Engineering, Lahore University of Management Sciences, Lahore 54792, Pakistan
}%

\date{\today}

\begin{abstract}

We study the effective quantum dynamics of a polymer quantized massless scalar field living on a polymer quantized homogeneous and anisotropic background. We use dust as internal time, with the spacetime given by the Bianchi-I metric. The gravitational theory is chosen to be different from standard general relativity, such that the anisotropy momenta appear as scalars in the action. This allows a simultaneous polymerization of the volume and the anisotropy variables. We compare our results with the standard polymerized Bianchi-I theory, and find that while differences exist between the two, there are regimes where both give rise to similar dynamics.

\end{abstract}

\maketitle

\section{Introduction} \label{intro}

The dynamics of the very early universe predict the existence of a classical singularity. Quantum cosmology aims to resolve this singularity by quantizing gravity. One major example of such a program is Loop Quantum Cosmology (LQC) \cite{Ashtekar:2011ni, Agullo_2023}, which implements ideas from Loop Quantum Gravity (LQG) in the cosmological sector \cite{Li:2018opr}. LQC has given rise to many testable predictions, including a resolution of the initial singularity. Whereas LQC works with the so-called `Ashtekar variables', polymer quantization \cite{Halvorson_2004, Ashtekar:2002sn} is a simpler alternate, that implements the central idea (discretization of spacetime) while working with standard General Relativity (GR) variables. Polymer quantization techniques have been extensively applied to both gravitational \cite{BenAchour:2018jwq, Montani:2018uay, Giovannetti:2021bqh, Giovannetti:2019ewe, Barca:2019ane, Giovannetti:2020nte, Barca:2021qdn} and matter systems \cite{Ashtekar:2002vh, Corichi:2007tf, Laddha:2010hp, Kreienbuehl:2013toa, Hossain:2009ru,  Hossain:2010eb, Hassan:2014sja, Hassan:2017cje, Ali:2017fhp, Mujtaba:2025tcc}.

Various types of cosmological models have been studied in the literature (at both the classical and the quantum level), including the homogeneous and isotropic Friedmann-Lemaitre-Robertson-Walker (FLRW) universe \cite{Agullo:2016tjh}, the homogeneous but anisotropic Bianchi models \cite{Campanelli:2006vb, Akarsu:2019pwn, Aluri:2022hzs, Hertzberg:2024uqy, Ashtekar:2009vc, deCesare:2019suk, Motaharfar:2023hil, Barca:2025fpu}, and inhomogeneous cosmologies \cite{Krasinski:1997yxj}. While the standard model of cosmology favors an FLRW universe \cite{Akarsu:2021max}, there are indications that other types of cosmologies might need to be considered \cite{DiValentino:2021izs}. In particular, the very early universe may have passed through anisotropic phases \cite{Misner:1969hg, 1971SvPhU..13..745B}. The simplest anisotropic model is the Bianchi-I model where the three independent spatial directions have three different scale factors \cite{Schucker:2014wca, Akarsu:2021max}.

In this work, we consider a Bianchi-I universe with a minimally coupled massless scalar field, and a pressureless dust field. The dust field is used to fix an internal reference clock, and hence obtain a reduced `physical' Hamiltonian \cite{Husain:2011tk, Husain:2011tm}. While almost all of the literature focuses on polymerizing just the gravitational, or just the matter sector (with few exceptions: \cite{Thiemann:1997rt, Laddha:2008em, Domagala:2012tq}), here, we polymer quantize both the gravitational and the matter degrees of freedom. This extends the treatment first introduced in \cite{Zulfiqar:2025aef} for an FLRW universe, and then in \cite{Zulfiqar:2025chv, Hassan:2026kxf} for a Bianchi-I universe.

The key difference from the latter is that we consider a modified theory of gravity here. The exact form of the full modified theory is left arbitrary, we just require it to be a time-reparametrization invariant theory for the Bianchi-I metric where the anisotropy momenta appear as scalars. The reason for this choice is the nature of polymer quantization: the variables used for polymerization are exponentials of the typical position or momentum variables, and the argument of an exponential must be a scalar quantity. For standard GR Bianchi-I, the anisotropy momenta are densities, and therefore cannot be polymerized directly. In \cite{Zulfiqar:2025chv}, this issue was resolved by first polymerizing the volume, obtaining an effective volume background, and then de-densitizing the momenta by using this effective volume to provide an appropriate density weight. Here, instead, we consider a modification where the momenta are scalars to begin with. This allows a simultaneous polymerization of both the volume and the anisotropies.

The remainder of this paper is organized as follows. Section \ref{model} introduces the model, outlines the essentials of polymer quantization, and derives the effective Hamiltonian. In Section \ref{dyn}, we examine the dynamics of the system and present numerical results for both pure gravity and gravity with the polymer quantized scalar field. In addition, we compare with the polymerized GR Bianchi-I model, and note similarities and differences. A summary of our results and concluding remarks are provided in Section \ref{con}. Throughout, we employ natural units with $c = \hbar = 8 \pi G = 1$.

\section{The Modified Bianchi-1 Hamiltonian} \label{model}

We start from the Bianchi-I line element written in terms of the three scale factors $a_i(t)$, and the lapse function $N(t)$,
\be\label{Bianchigen}
ds^2=-N^2(t)dt^2+a_1^2(t)dx^2+a_2^2(t)dy^2+a_3^2(t)dz^2.
\ee
The three directional Hubble parameters are defined as, 
\be\label{direc hubble}
H_i=\frac{\dot{a_i}}{a_i},
\ee
with the mean Hubble parameter ($H_b$) given as,
\be\label{mean hubble}
H_b = \frac{{1}}{3}\left(H_1+H_2+H_3\right) = \dfrac{\dot{v}}{3v},
\ee
where $v=a_1a_2a_3$ is the volume. Another variable of interest that measures the anisotropy of spacetime is the shear, which is defined as,\footnote{Here we use a different notation for the shear than the standard one ($\sigma$), which we use later for a different variable.}
\be \label{direc shear}
\Sigma_i=H_i-H_b
\ee
and, the shear scalar,
\be \label{shear1}
\Sigma^2=\frac{1}{3}\left(\Sigma_1^2+\Sigma_2^2+\Sigma_3^2\right).
\ee
Our next step is to transform to the Misner anisotropy variables $(\beta_+, \beta_-)$ given as,
\bea \label{relation}
a_1(t)=v^{1/3} e^{\beta_+ +\sqrt{3}\beta_-},~~~~~~~a_2(t)=v^{1/3} e^{\beta_+ -\sqrt{3}\beta_-},~~~~~~~~
a_3(t)=v^{1/3} e^{-2\beta_+}.
\eea
On this gravitational background, we introduce a minimally coupled pressureless dust field $T$ that will serve as an internal clock, and a minimally coupled massless scalar field $\phi$ that acts as the matter content.  Both the scalar and the dust fields have to be spatially homogeneous to be consistent with the homogeneity of the background universe.

Our goal is to polymer quantize both the gravitational and the matter sectors. In \cite{Zulfiqar:2025chv} (following the method first introduced in \cite{Hossain:2009ru}), it was shown that for a consistent polymer quantization, the canonical momenta of the basic variables have to be scalars. For standard GR, it turns out that the canonically conjugate momenta to the anisotropies $(\beta_+, \beta_-)$ are densities and \emph{not} scalars. In \cite{Zulfiqar:2025chv}, this issue was resolved by first polymerizing the volume variable, obtaining an effective volume background $v$, and then using this effective background to provide the necessary density weight to de-densitize the anisotropies. 

Here, we propose an alternate theory by postulating the following time-reparametrization invariant action,
\be
\label{mod-act}
S = V_0 \int N dt ~ \dfrac{4}{3v N^2} \left( -\dot{v}^2 + 9 \dot{\beta}_{+}^2  + 9 \dot{\beta}_{-}^2 \right) + S_M,
\ee
where,
$V_0 = \int d^3x $ is the fiducial volume (which we set to 1), and $S_M$ is the (minimally coupled) matter action. This can be recast into a Hamiltonian form by defining the conjugate momenta and performing a Legendre transformation, which gives,
\be
S = \int dt ~ \left(p_v \dot{v} + p_+ \dot{\beta}_+ + p_- \dot{\beta}_- + \pp \dot{\phi} + p_T \dot{T} - N(H_G + H_M) \right),
\ee
where,
\bea
H_G &=& \frac{v}{48}(-9 p_{v}^2 + p_{+}^2 + p_{-}^2)+v\Lambda, \text{~~~and,} \\ 
H_M &=& \frac{p_{\phi}^2}{2v} + p_T,
\eea
are the gravitational and the matter Hamiltonian respectively, and $\Lambda$ is the cosmological constant. We note that the matter Hamiltonian takes the standard form, whereas the gravitational part is different from standard GR\footnote{Standard GR has $H_G= \dfrac{v}{48} \left(-9 p_v^2 + \dfrac{p_+^2}{v^2} + \dfrac{p_-^2}{v^2}\right) + v\Lambda$.}  -- in particular, all the gravitational momenta (including both of the anisotropy momenta) are now scalars, and thus can be polymerized directly. This is our primary reason for choosing the form of the action (\ref{mod-act}), where the anisotropy velocities are multiplied with a different function of volume than in GR. Let us also note that the isotropic (FLRW) limit of this modified theory is the same as that of GR.

Since this theory is time-reparametrization invariant, the total Hamiltonian is constrained to vanish: $H_G + H_M \approx 0$ (enforced by the lapse function $N$). We choose the dust field as an internal clock, $t = -T$, and explicitly solve the classical Hamiltonian constraint to obtain a reduced physical Hamiltonian (for further details, we refer to \cite{Husain:2011tk, Husain:2011tm}, and we work with the conventions introduced in \cite{Hassan_2017}),
\be
\label{phys-ham}
H_p = p_T = \frac{v}{48}(9 p_{v}^2 - p_{+}^2 - p_{-}^2) - \frac{p_{\phi}^2}{2v}-v\Lambda.
\ee

Before proceeding to quantization, let us first analyze the classical dynamics of this theory without the scalar field or the cosmological constant. The equations of motion are,
\begin{align}
    \dot{v}(t)&=\dfrac{3}{8}vp_v, ~~ \dot{\beta_\pm}(t) = -\dfrac{1}{24} vp_\pm, ~~ \dot{p_\pm}(t) = 0, \nn \\
    \dot{p_v}(t)&=-\dfrac{1}{48}\left(9p_v^2-p_+^2-p_-^2\right).
\end{align} 
Noting that $p_\pm$ are constants of motion, the above equations can be solved directly to get,
\bea
v(t) &=& C \sinh^2{\bar{t}}, ~~~~ p_v(t) = \frac{k}{3} \coth{\bar{t}}, \nn \\
\beta_\pm(t) &=& - \frac{C p_\pm}{6 k} \left( 2 \bar{t} + \sinh{2 \bar{t}} \right)+ \beta^0_{\pm},
\eea
where $\bar{t} = k(t-t_0)/16$, $k = \sqrt{p_+^2 + p_-^2}$, and $t_0, C, \beta^0_{\pm}$ are integration constants.\footnote{A singularity occurs in this theory as well, at $t=t_0$, where the volume hits zero.} A further condition on the initial data $3 \left|p_v\right| > k$ is required to ensure that the physical Hamiltonian is always positive.\footnote{The physical Hamiltonian is the dust energy density, and for a physical dust, it has to remain strictly positive.}

\begin{figure}[h!]
    \centering
    \begin{subfigure}{0.5\textwidth}
        \centering
        \includegraphics[scale=0.3]{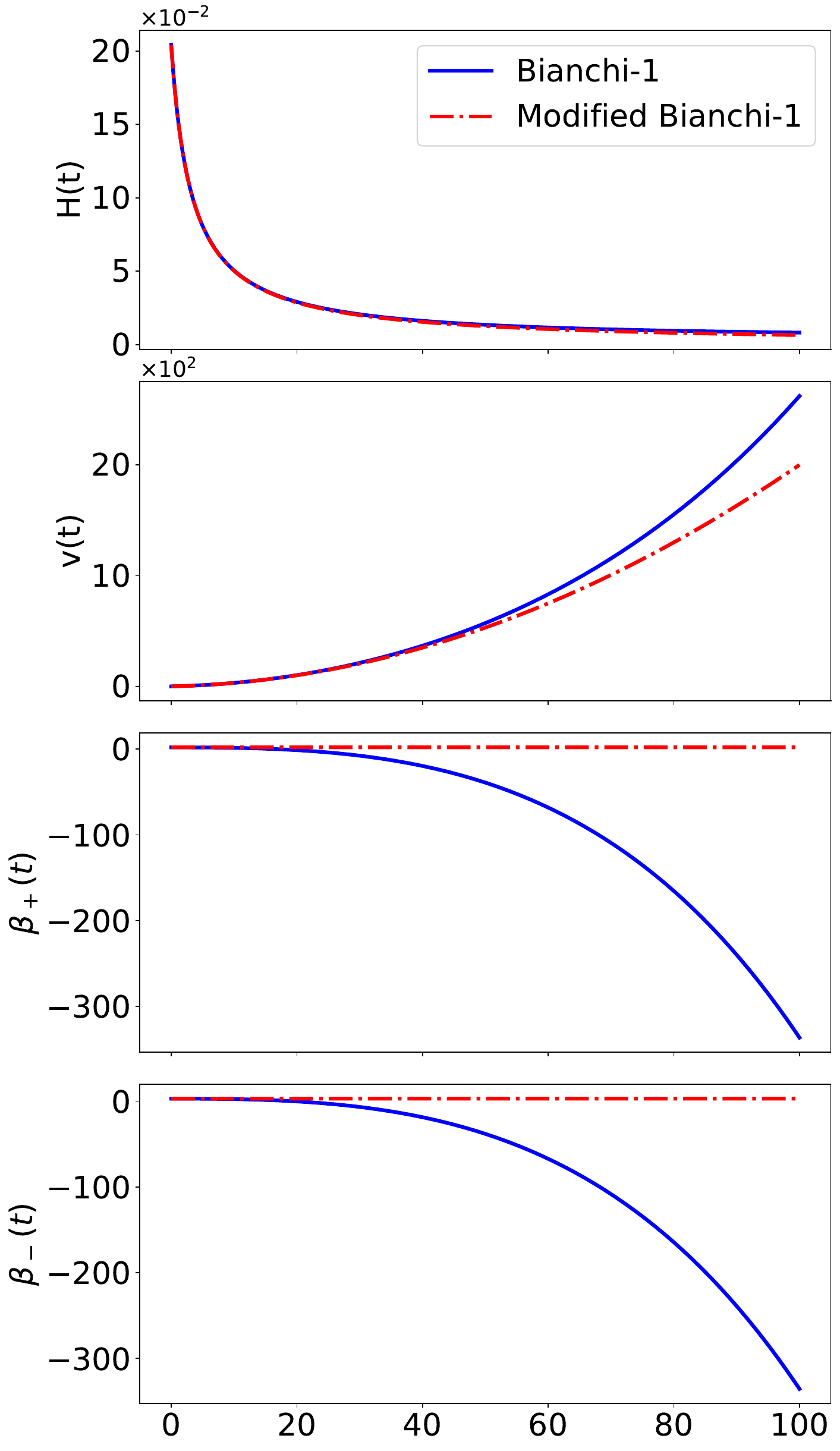}
        \caption{\label{fig-gravity1}  The two dynamics.}
    \end{subfigure}%
    \begin{subfigure}{0.5\textwidth}
        \centering
        \includegraphics[scale=0.3]{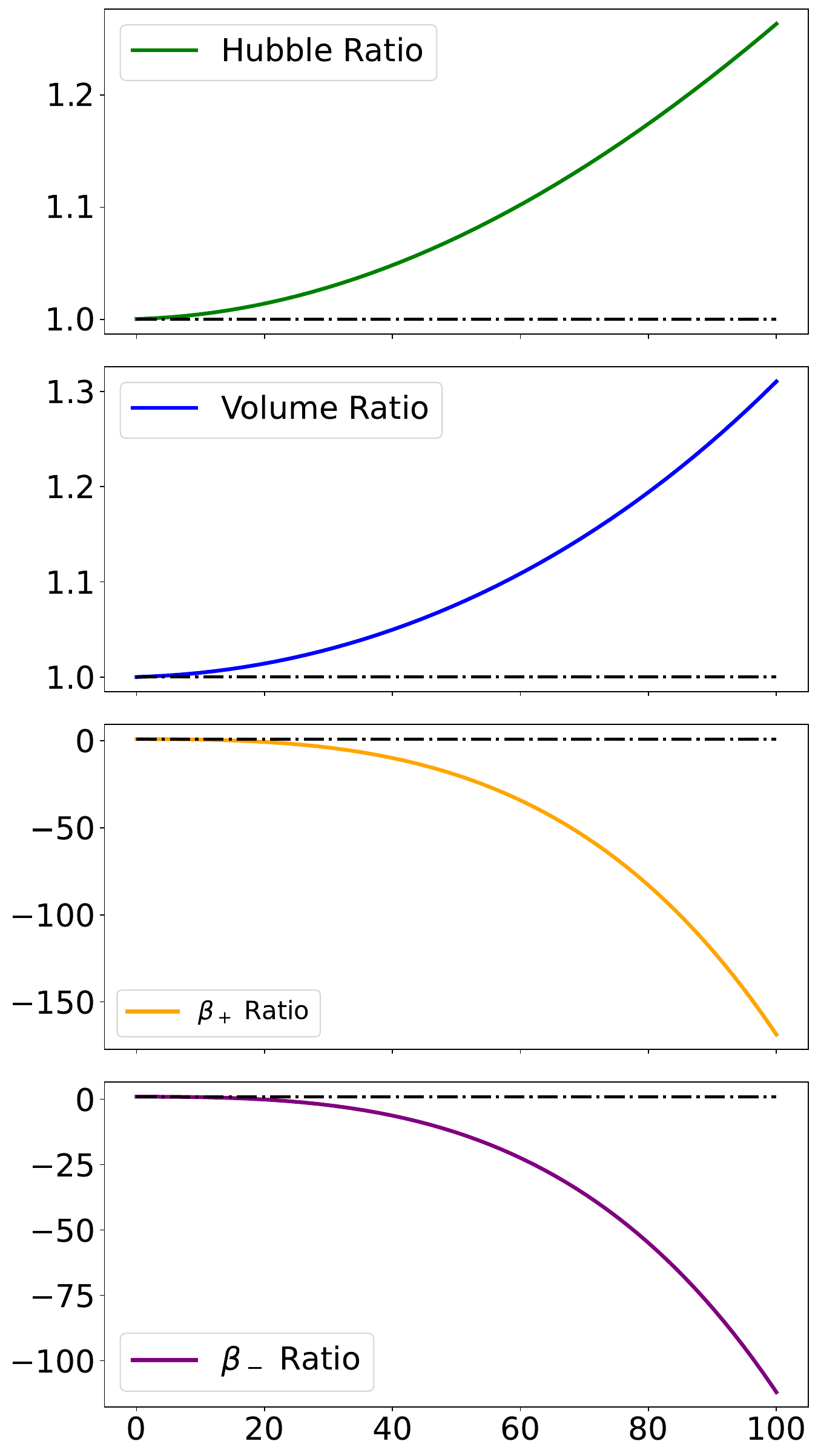}
        \caption{\label{fig-gravityratio1}  Their ratios.}
    \end{subfigure}%
    \caption{Comparison of the classical dynamics of Modified Bianchi-I and GR Bianchi-I. The black dashed line in the right panels indicates where the ratio is unity.}
    \label{classical-gravity-comp}
\end{figure}

A sample time evolution of the Hubble parameter, volume and anisotropies for this theory along with a comparison with the standard GR Bianchi-I theory (for the same initial conditions and parameter values) is shown in Figure \ref{classical-gravity-comp} (initial data was taken to be $(v,  \beta_+, \beta_-, p_\pm)|_{t=0} = (2, 2, 3, 0.1)$, $p_v$ is computed for $H_p=1$, and $\Lambda = 0$). The left panel shows the dynamics of the two theories, and the right panel shows their respective ratios. For the modified case, we find that the initial singularity persists, the universe expands as time goes on (albeit with a decreasing rate), and the anisotropies grow with time. This last point is one of the key differences from standard GR: in standard GR Bianchi-I, the anisotropies remain bounded at late times. For the modified theory presented here, the anisotropies grow without bound at late times (this is clear from the two Hamiltonians as well, where for GR, the anisotropy momenta are suppressed by factors of volume, whereas for the modified theory, the anisotropy momenta are multiplied by factors of volume). We now proceed to the polymer quantization of this theory.

\subsection{Polymer quantization of Bianchi-I}\label{Gravity}

Since the Bianchi-I spacetime has three independent degrees of freedom, its polymer quantization is essentially three copies of the polymer quantization of a homogeneous and isotropic universe \cite{Zulfiqar:2025aef}. We work in the polymer representation where there is a fundamental discreteness in the `coordinate' degrees of freedom $(v,\beta_\pm)$. The corresponding Weyl variables for the momenta are, $(U_v,~U_\pm)=(\exp{(i\lambda_v p_v)},~\exp{(i\lambda_\pm p_\pm)})$, where $(\lambda_v,~\lambda_\pm)$ represent the polymer scale for the volume, and anisotropies respectively. These three polymer scales can be distinct in general, and we will explore this possibility below. Note that, as emphasized earlier, directly exponentiating the momenta is possible here since they are scalars in this modified theory. The Weyl variables obey the Poisson bracket relations,
\be
\{v,U_v\} = i \lambda_v U_v,~~ \{\beta_\pm,U_\pm\} = i \lambda_\pm U_\pm.
\ee
We now polymer quantize this theory by promoting the above relations to commutator relations on a suitable Hilbert space. For any given degree of freedom, the Hilbert space is given by the space of square integrable functions on the Bohr compactification of the real line $L^2(\mathbb{R}_{Bohr})$. The full Hilbert space then is given as the tensor product of the three Hilbert spaces corresponding to each degree of freedom,
\be
\mathcal{H}_{poly}=\mathcal{H}_{poly}^v \otimes \mathcal{H}_{poly}^+ \otimes \mathcal{H}_{poly}^-.
\ee
The basis states are given by $\big{|}v,w,z \big{>}$, with the inner product,
\be
\big{<}v,w,z \big{|}v',w',z' \big{>}=\delta_{v, v'}\delta_{w, w'} \delta_{z, z'},
\ee
where ${\delta_{j, j'}},$ $j\in \{v,w,z\}$ is the generalization of the Kronecker delta to real numbers. The action of the basic operators on these states is given as,
\bea
\widehat{v}  \big{|}v,w,z\big{>} = v \big{|}v,w,z\big{>} &,& ~~~ \widehat{\beta}_+  \big{|}v,w,z\big{>} = w \big{|}v,w,z\big{>}, ~~~ \widehat{\beta}_-  \big{|}v,w,z\big{>} = z \big{|}v,w,z\big{>}, \nn \\ 
\widehat{U}_v  \big{|}v,w,z\big{>}= \big{|}v +\lambda_v,w,z \big{>}&,& ~~~ \widehat{U}_{+} \big{|}v,w,z\big{>}= \big{|}v, w +\lambda_+, z \big{>}, ~~~ \widehat{U}_{-} \big{|}v,w,z\big{>}= \big{|}v,w,z +\lambda_- \big{>}.
\eea
Hence, the $\widehat{U}_j$ operators act as translations by a finite amount $\lambda_j$. We choose to work in a `super-selection' sector of this Hilbert space which essentially corresponds to a lattice in the three directions $v,w,$ and $z$ with corresponding lattice lengths $\lv, \ls,$ and $\lm$ respectively. As the $\lambda_j \rightarrow 0$ limits do not exist in this Hilbert space, the unitary shift operators $\widehat{U}_v,\widehat{U}_\pm$ are not weakly continuous in their respective polymer scales, and hence, the momentum operators (which correspond to infinitesimal translations in coordinate space) do not exist. We define these operators indirectly from the classical expansion of the exponentials $\exp{(i\lambda_v p_v)}$ and $\exp{(i\lambda_\pm p_\pm)}$ as,
\bea
\widehat{p}_v \equiv \frac{\widehat{U}_v-\widehat{U}_v^\dagger}{2i\lambda_v},~~~~\widehat{p}_{\pm} \equiv \frac{\widehat{U}_\pm-\widehat{U}_\pm^\dagger}{2i\lambda_{\pm}}.
\eea
With this definition, the gravitational Hamiltonian is given as,
\be
\widehat{H_g}=\frac{1}{48 }(-9\widehat{p}_{v}\widehat{v}\widehat{p}_{v}+\widehat{v}\widehat{p}_{+}^2+\widehat{v}\widehat{p}_{-}^2).
\ee

We now study the effective dynamics \cite{Rovelli:2013zaa} obtained from this Hamiltonian by computing its expectation value in a semi-classical Gaussian state \cite{Husain:2006uh, Taveras:2008ke} given as,
\bea \label{Gaussian}
\big{|} \psi \big{>} &=& \frac{1}{\mathfrak{R}}\sum_{-\infty}^{+\infty} B_k  \big{|}v,w,z\big{>}, \nn \\
B_k &=& \exp{\left({-\dfrac{(v-v_0)^2}{2\sigma_{v}^2}} -\dfrac{(w-w_0)^2}{2\sigma_{+}^2} -\dfrac{(z -z_0)^2}{2\sigma_{-}^2} \right)} \exp{(-ip_v v -ip_+ w -i p_- z)},
\eea
where, $\mathfrak{R}$ is a normalization constant, $(v_0,p_v), ~(w_0, p_+), ~(z_0, p_-)$ are the peaking values for the volume and anisotropies, and their conjugate momenta respectively,\footnote{Here $v=v_0+k\lambda_v,$ $w=w_0+k\lambda_+$ and $z=z_0+k\lambda_-$.} and $\sigma_v, ~\sigma_\pm$ are the Gaussian state widths for each variable. The expectation value is computed to be (setting the peaking value of volume $v_0 = v$),
\bea \label{H_g}
\big{<}\widehat{H_g}\big{>}&=&\frac{-v}{96}\left(\frac{1}{\lambda_+^2}e^{-\lambda_+^2/\sigma_+^2}\cos{(2\lambda_+p_+)} 
 +\frac{1}{\lambda_-^2}e^{-\lambda_-^2/\sigma_-^2}\cos{(2\lambda_-p_-)}\right. \nn \\
&~&\qquad\left. -\frac{9}{\lambda_v^2}e^{-\lambda_v^2/\sigma_v^2}\cos{(2\lambda_v p_v)}- \frac{1}{\lambda_+^2} -\frac{1}{\lambda_-^2} +\frac{9}{\lambda_v^2}\right)
\eea

\subsection{Coupling to polymer matter}

We now couple a polymer quantized massless scalar field to the effective gravitational background given by the Hamiltonian (\ref{H_g}). The fundamental matter variables are chosen to be,
\be
\Phi = v\phi ~,~ U_\phi = \exp \left( \dfrac{i \lambda_{\phi} p_\phi}{v} \right),
\ee
where $\lp$ is the matter polymer scale parameter, and the variable $v$ represents the peaking value of the volume which is necessary to provide the appropriate density weight \cite{Hossain:2009ru, Zulfiqar:2025aef, Zulfiqar:2025chv}. The basis states are represented by $\big{|} \mu\big{>}$ with the orthogonality relation,
\be
 \big{<} \mu\big{|} \mu'\big{>} = \delta_{\mu,\mu'},
\ee
and operator action,
\be
\widehat{\Phi}  |\mu \big{>} = \mu |\mu \big{>} ~,~ \widehat{U}_\phi  |\mu \big{>}= |\mu + \lp \big{>}.
\ee
Once again, the momentum operator $\widehat{p}_\phi$ has to be defined indirectly as,
\be
\widehat{\pp}=\frac{v}{2i{\lp}} \left( \widehat{U}_\phi -\widehat{U}_\phi^\dag \right).
\ee
We now compute the expectation value of the scalar field Hamiltonian ($\pp^2/2v$) in a semi-classical Gaussian state taken to be,
\bea \label{scalar-stat}
|\chi\big> &=& \frac{1}{\widetilde{\mathfrak{N}}}\sum_{-\infty}^{+\infty} C_k |\mu_k\big>, \nn \\
C_k &=& \exp \left( {\frac{-(\phi_k-\phi)^2}{ {2\sigma_{\phi}^2}}} \right)  \exp \left( -i p_\phi \phi_k \right),
\eea
where, $(\phi,\pp)$ are the peaking values for the scalar field and its conjugate momentum, $\sp$ is the state width, and $\widetilde{\mathfrak{N}}$ is a normalization factor.\footnote{Here $\phi_k=\mu_k/v$.} The expectation value is computed to be,
\be
\label{hphi-eff}
\big{<} \widehat{H}_{\phi} \big{>} = -\frac{v}{4\lambda_\phi^2}\left( e^{ -\lambda_{\phi}^2/v^2 \sigma_\phi^2 } \cos\left(\frac{2\lambda_{\phi}p_\phi}{v}\right) -1 \right).
\ee
The total physical Hamiltonian is the sum of the gravitational (\ref{H_g}) and the matter (\ref{hphi-eff}) Hamiltonians,
\bea
\label{poly-phys-ham}
H_p &=& \frac{v}{96}\left(\frac{1}{\lambda_+^2}e^{-\lambda_+^2/\sigma_+^2}\cos{(2\lambda_+ p_+)} + \frac{1}{\lambda_-^2}(e^{-\lambda_-^2/\sigma_-^2}\cos{(2\lambda_- p_-)}
-\frac{9}{\lambda_v^2}e^{-\lambda_v^2/\sigma_v^2}\cos{(2\lambda_v p_v)}\right)\nn \\ &+& 
\frac{v}{4\lambda_\phi^2} e^{ -\lambda_{\phi}^2/v^2 \sigma_\phi^2 } \cos\left(\frac{2\lambda_{\phi}p_\phi}{v}\right)
- \frac{v}{96}\left(\frac{1}{\lambda_+^2}+\frac{1}{\lambda_-^2}-\frac{9}{\lambda_v^2}\right)-\frac{v}{4\lambda_\phi^2}.
\eea

\section{Effective Polymer Dynamics}\label{dyn} 

We now turn to describing the dynamics generated (in dust time) by the effective physical Hamiltonian (\ref{poly-phys-ham}), which contains the effects of polymer quantization in both the gravitational sector (given by a modified Bianchi-I universe) and the matter sector (represented by a massless scalar field). The equations of motion are (where an overdot represents differentiation with respect to dust time),
\bea \label{gra+sca}
\dot{v}&=&\frac{9v}{48\lambda_v}e^{-\lambda_v^2/\sigma_v^2}\sin{(2\lambda_v p_v)},\nn \\
\dot{\beta}_{\pm}&=&-\frac{v}{48\lambda_\pm}e^{-\lambda_\pm^2/\sigma_\pm^2}\sin{(2\lambda_\pm p_\pm)}, \nn \\
\dot{\phi}~~&=&-\frac{1}{2\lambda_{\phi}} e^{ -\lambda_{\phi}^2/v^2 \sigma_\phi^2 }\sin\left(\frac{2\lambda_{\phi}p_\phi}{v}\right), \nn \\
\dot{p}_{v}&=&\frac{-1}{96}\left(\frac{1}{\lambda_+^2}e^{-\lambda_+^2/\sigma_+^2}\cos{(2\lambda_+ p_+)} + \frac{1}{\lambda_-^2}(e^{-\lambda_-^2/\sigma_-^2}\cos{(2\lambda_- p_-)}
-\frac{9}{\lambda_v^2}e^{-\lambda_v^2/\sigma_v^2}\cos{(2\lambda_v p_v)}\right)\nn \\&-&e^{ -\lambda_{\phi}^2/v^2 \sigma_\phi^2 }\left(\cos\left(\frac{2\lambda_{\phi}p_\phi}{v}\right) \left(  \frac{1}{2v^2\sigma_{\phi}^2} \right)
+ \sin\left(\frac{2\lambda_{\phi}p_\phi}{v}\right) \left( \frac{p_{\phi}}{2v\lambda_{\phi}} \right)  \right)-\frac{1}{4\lambda_\phi^2}\left( e^{ -\lambda_{\phi}^2/v^2 \sigma_\phi^2 } \cos\left(\frac{2\lambda_{\phi}p_\phi}{v}\right) -1 \right),\nn \\
&+&  \frac{1}{96}\left(\frac{1}{\lambda_+^2}+\frac{1}{\lambda_-^2}-\frac{9}{\lambda_v^2}\right)+\frac{1}{4\lambda_\phi^2}\nn \\
\dot{p}_{\pm}&=&0, \nn \\
\dot{p}_{\phi} &=& 0,
\eea
and, the mean Hubble parameter $H_b$ is given as,
\bea
H_b=\frac{\dot{v}}{3v}=\frac{3}{48\lambda_v}e^{-\lambda_v^2/\sigma_v^2}\sin{(2\lambda_v p_v)}.
\eea

We perform numerical evolutions for various sets of initial conditions $(v, p_v,\beta_+,p_+,\beta_-,p_-, \phi, \pp)|_{t=0}$, and for different parameter choices $(\lambda_v, \lambda_+, \lambda_-, \lambda_\phi, \sigma_v, \sigma_+, \sigma_-, \sigma_\phi, \Lambda)$. The initial data are selected so that the physical Hamiltonian (\ref{poly-phys-ham}) is strictly non-negative. Moreover, because the physical Hamiltonian in dust time is a constant of motion (time-independent), the dust energy density remains non-negative throughout the entire evolution. We also note that, the anisotropy and the scalar field momenta are constants of motion, the corrections incorporated by the state widths $\sigma$ vanish in the limit that these states are sharply peaked ($\sigma \rightarrow \infty$), and that polymer effects are controlled by the four (apriori independent) polymer parameters $(\lambda_v, \lambda_+, \lambda_-, \lambda_\phi)$.

\subsection{Effective Bianchi-I dynamics in dust time}\label{dyn1}

\begin{figure}[h!]
\begin{center}
\includegraphics[scale=0.22]{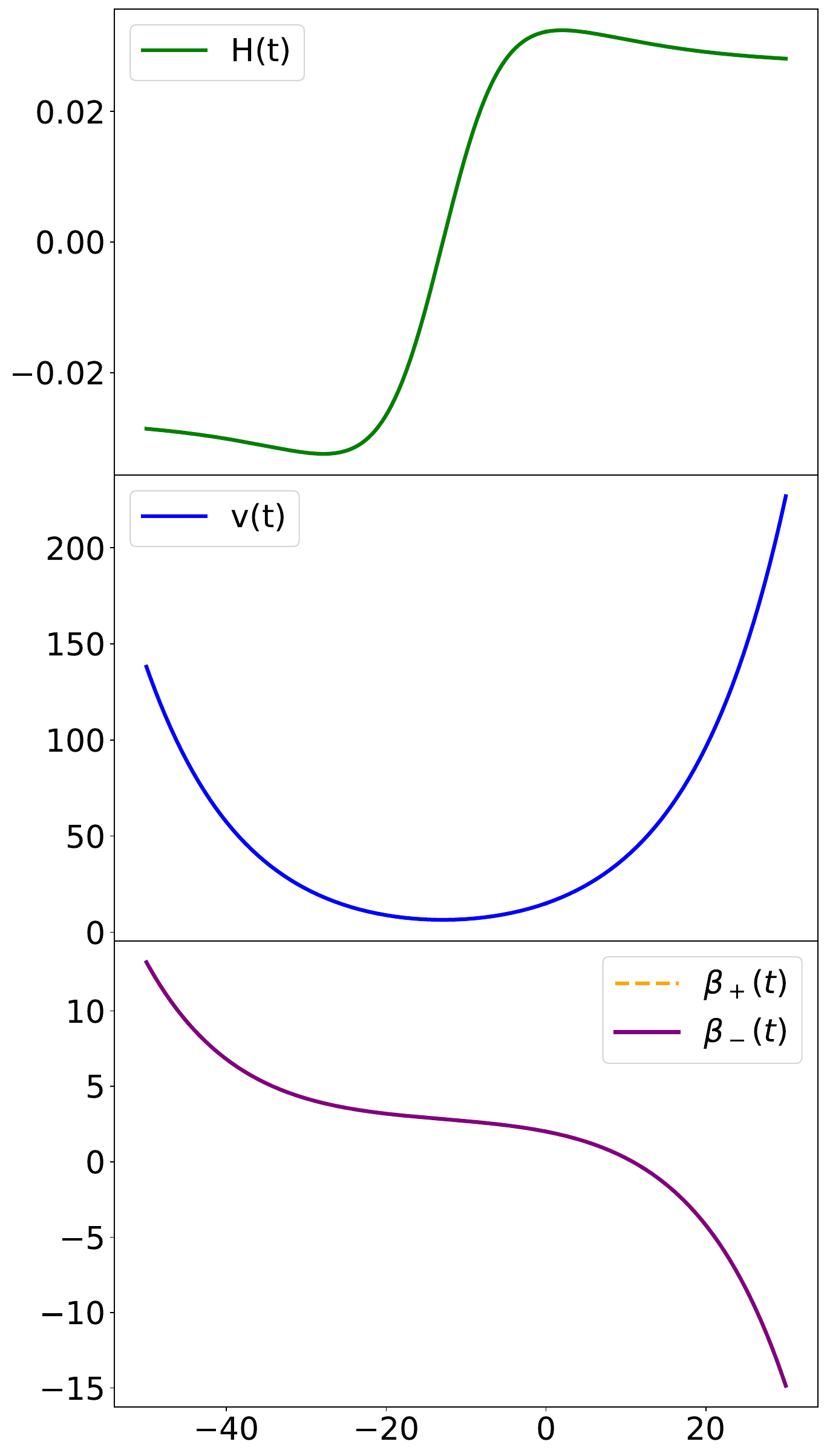}
\end{center}
\caption{\label{fig-gvaryh02} Results of a typical simulation showing the (dust) time evolution of the Hubble parameter, volume and anisotropies. Both anisotropies show same dynamics since the initial conditions are kept the same.}
\end{figure}

\begin{figure}[h!]
    \centering
    \begin{subfigure}{0.33\textwidth}
        \centering
        \includegraphics[width=\linewidth]{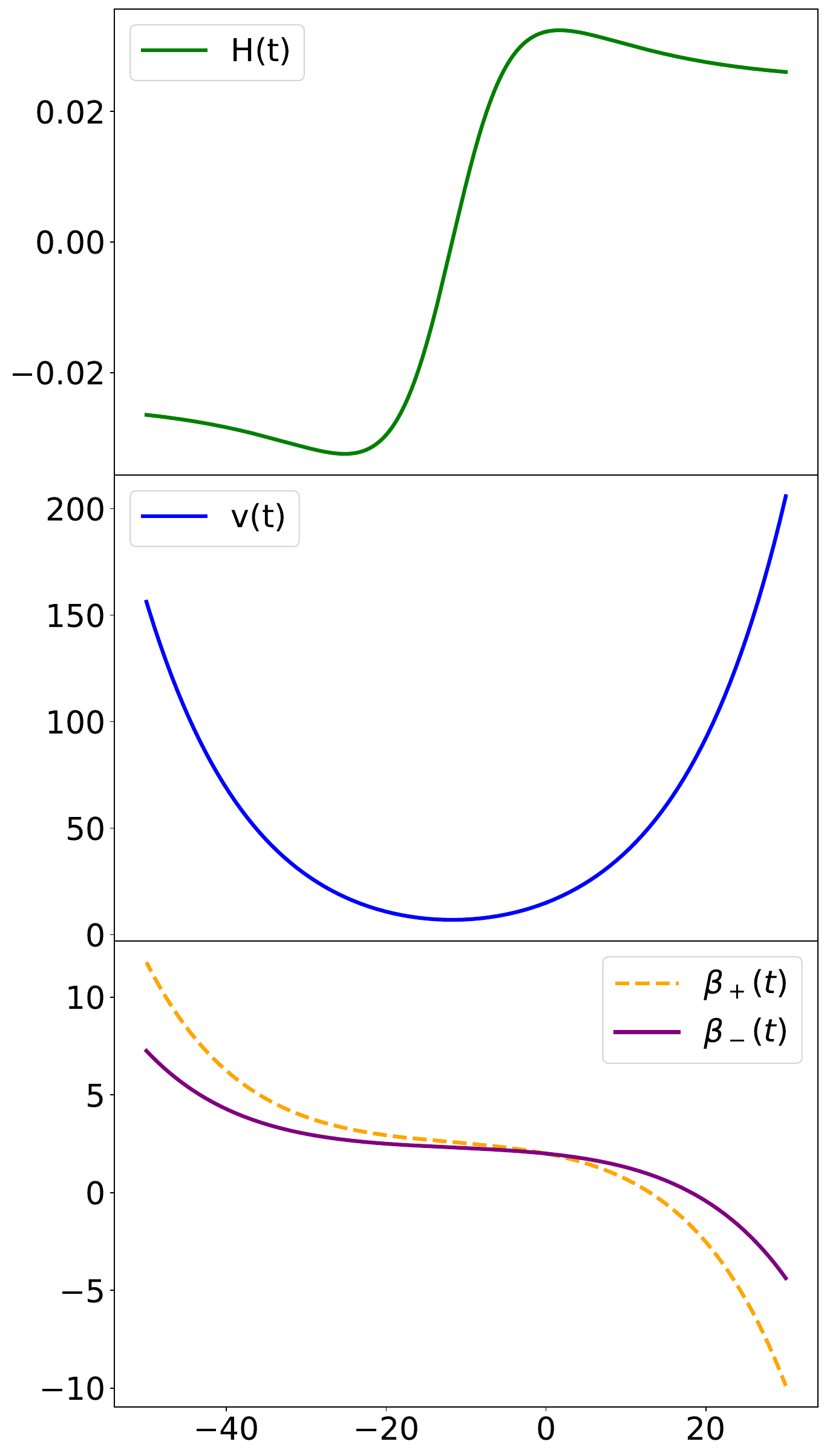}
        \caption{The two anisotropy polymer scales are varied with $\lambda_+=1$ and $\lambda_-=1.2$.}
        \label{fig:hubble}
    \end{subfigure}%
    \hfill
    \begin{subfigure}{0.33\textwidth}
        \centering
        \includegraphics[width=\linewidth]{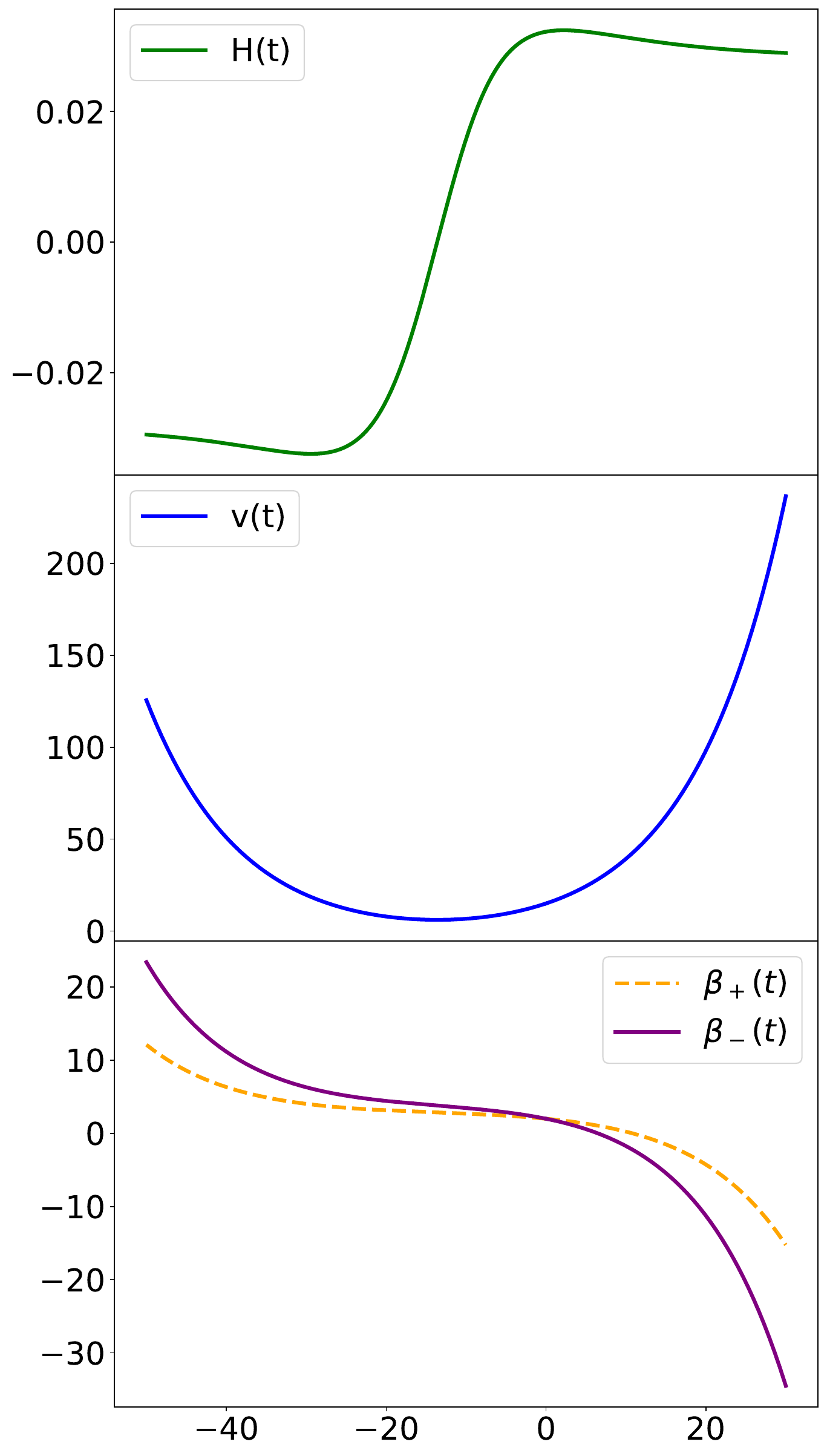}
        \caption{The two anisotropy state widths are varied with $\sigma_+=1$ and $\sigma_-=2$.}
        \label{fig:volume}
    \end{subfigure}%
    \hfill
    \begin{subfigure}{0.33\textwidth}
        \centering
        \includegraphics[width=\linewidth]{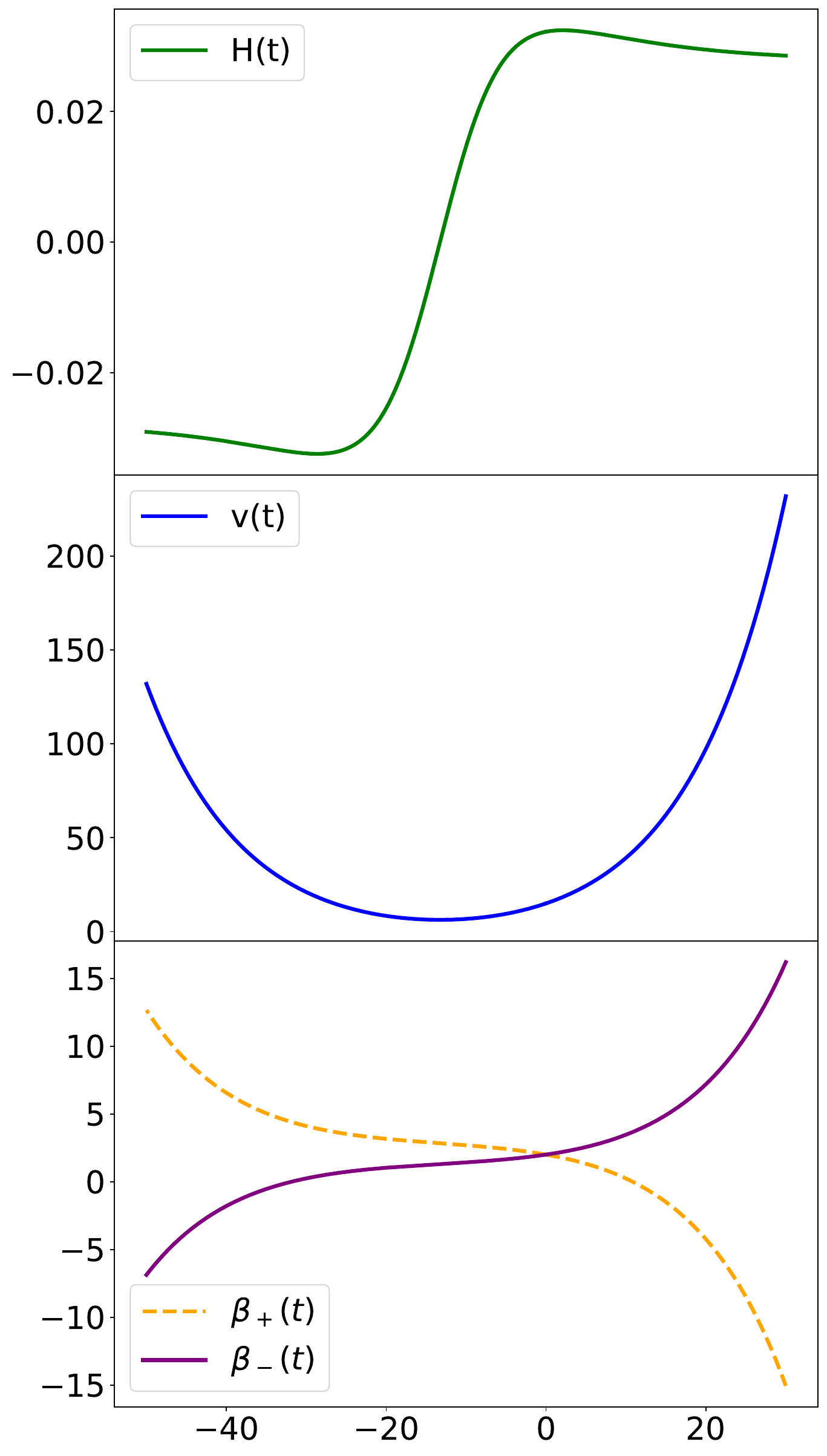}
        \caption{Initial conditions for the two anisotropy momenta are varied with $p_+ = 1$ and $p_- = 2$.}
        \label{fig-gvaryh0}
    \end{subfigure}
    \caption{Time evolution of different cosmological quantities with varying parameter values and initial conditions.}
    \label{fig:all_three}
\end{figure}

We first turn to describing the effective polymer dynamics of the gravitational sector, and then in the later subsection, will look at the effective dynamics with the polymer scalar field included. Figure \ref{fig-gvaryh02} shows the results of a typical simulation, and Figure \ref{fig:all_three} shows the effects of changing various parameters and initial conditions (the initial conditions were chosen to be $(v,p_v, \beta_\pm, p_\pm)|_{t=0} = (15, 0.56, 2, 1)$, and the parameter values were taken to be $(\lambda_v, \lambda_\pm, \sigma_v, \sigma_\pm, \Lambda) = (1.5,1, 3,1,0)$; in figures where various parameters and initial conditions are varied, the captions indicate which variable was changed). 
 
Figure \ref{fig-gvaryh02} shows that when all anisotropy parameters are set equal with identical initial conditions for the corresponding variables, both anisotropies have the same evolution. The dynamics of the volume variable indicates a bouncing universe with expansion taking place before and after the bounce. In Figure \ref{fig:all_three}, we illustrate how the evolution of anisotropies with respect to dust time changes when varying the polymer scales, state widths, and initial data. This change in parameters also affects the evolution of the volume variable, and the location of the quantum bounce.

\subsection{Polymer Bianchi-I with a polymer scalar field}

\begin{figure}[h!]
    \centering
    \begin{subfigure}[t]{0.33\textwidth}
        \centering
        \includegraphics[width=\linewidth]{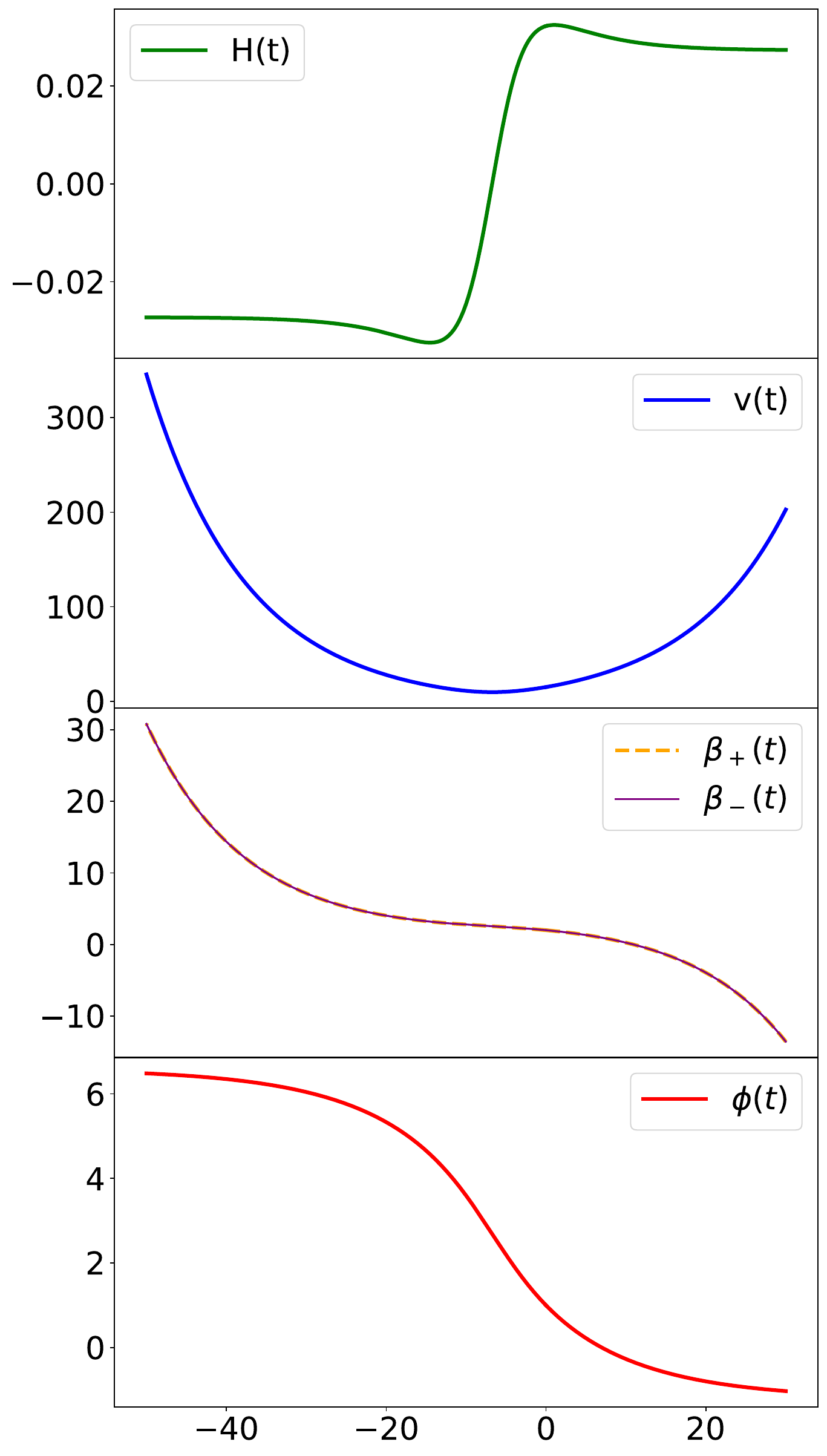}
        \caption{Same parameter values and initial conditions.}
        \label{fig-gvaryh1}
    \end{subfigure}%
    \hfill
    \begin{subfigure}[t]{0.33\textwidth}
        \centering
        \includegraphics[width=\linewidth]{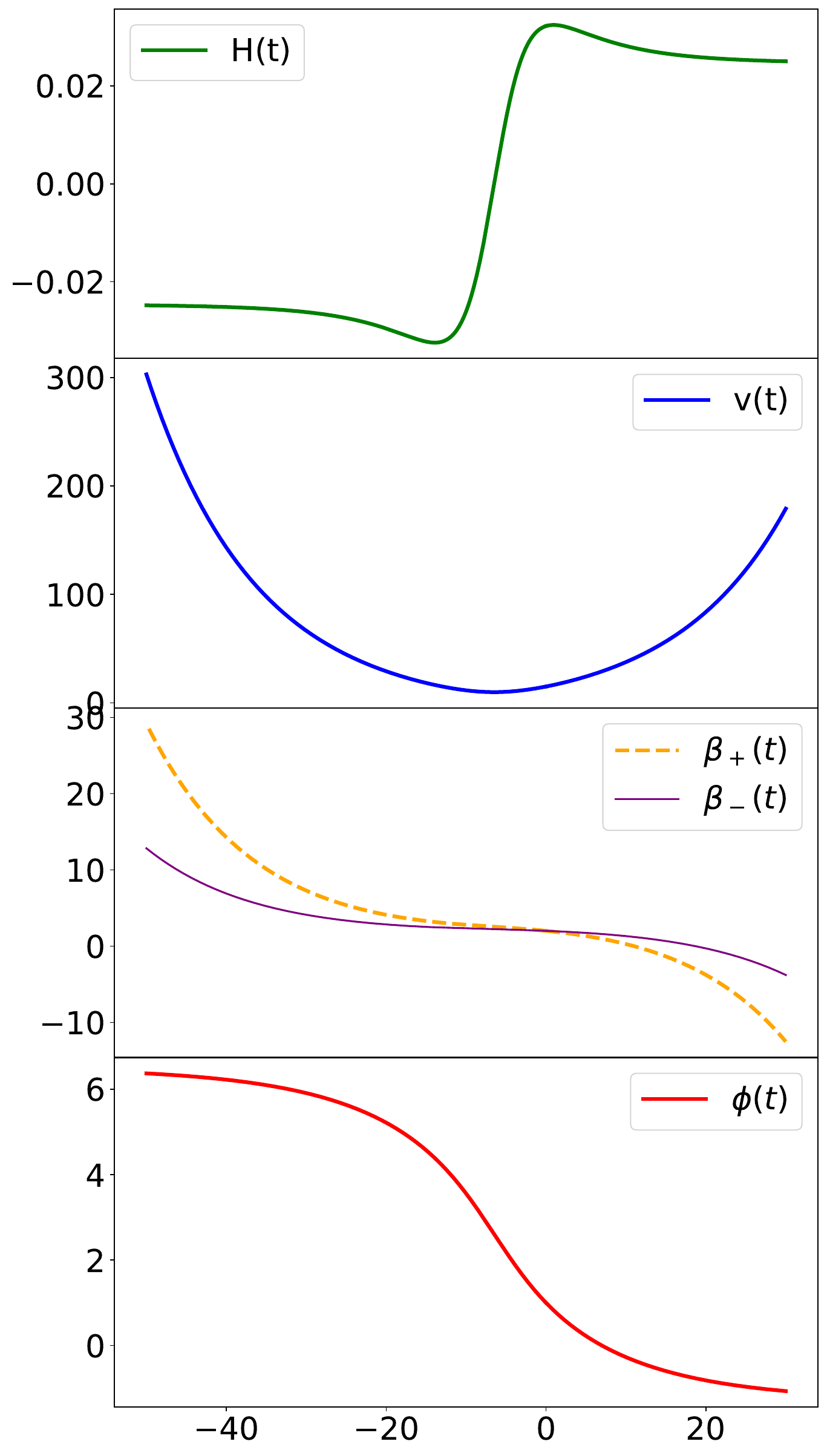}
        \caption{The two anisotropy polymer scales are varied with $\lambda_+=1$ and $\lambda_-=1.2$.}
        \label{fig-gvaryh2}
    \end{subfigure}%
    \hfill
    \begin{subfigure}[t]{0.33\textwidth}
        \centering
        \includegraphics[width=\linewidth]{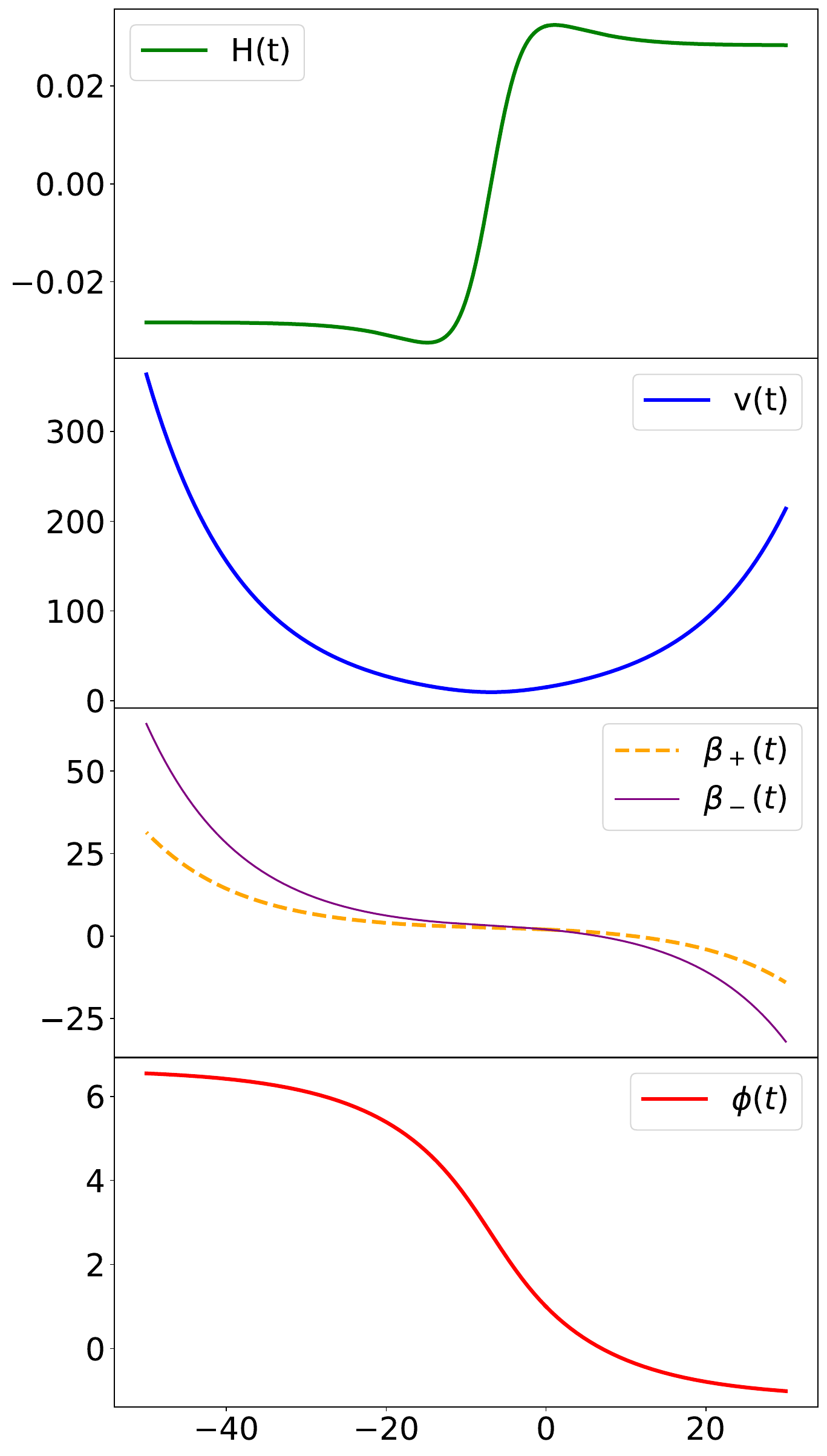}
        \caption{The two anisotropy state widths are varied with $\sigma_+=1$ and $\sigma_-=2$.}
        \label{fig-gvaryh3}
    \end{subfigure}
    \caption{Time evolution of cosmological quantities and the scalar field for varying parameter values.}
    \label{fig:all_three1}
\end{figure}

We now consider the full system of differential equations (\ref{gra+sca}), which govern the polymerized modified Bianchi-I coupled to a polymerized scalar field, and solve them numerically to analyze the resulting dynamics. Figure \ref{fig:all_three1} shows a typical evolution, and the effect of varying the anisotropy parameters (the same initial data was used as before along with $(\phi, p_\phi)|_{t=0} = (1,3)$, and $(\lambda_\phi, \sigma_\phi)=(1,1)$). 

\begin{figure}[h!]
    \centering
    \begin{subfigure}[t]{0.5\textwidth}
        \centering
        \includegraphics[scale=0.3]{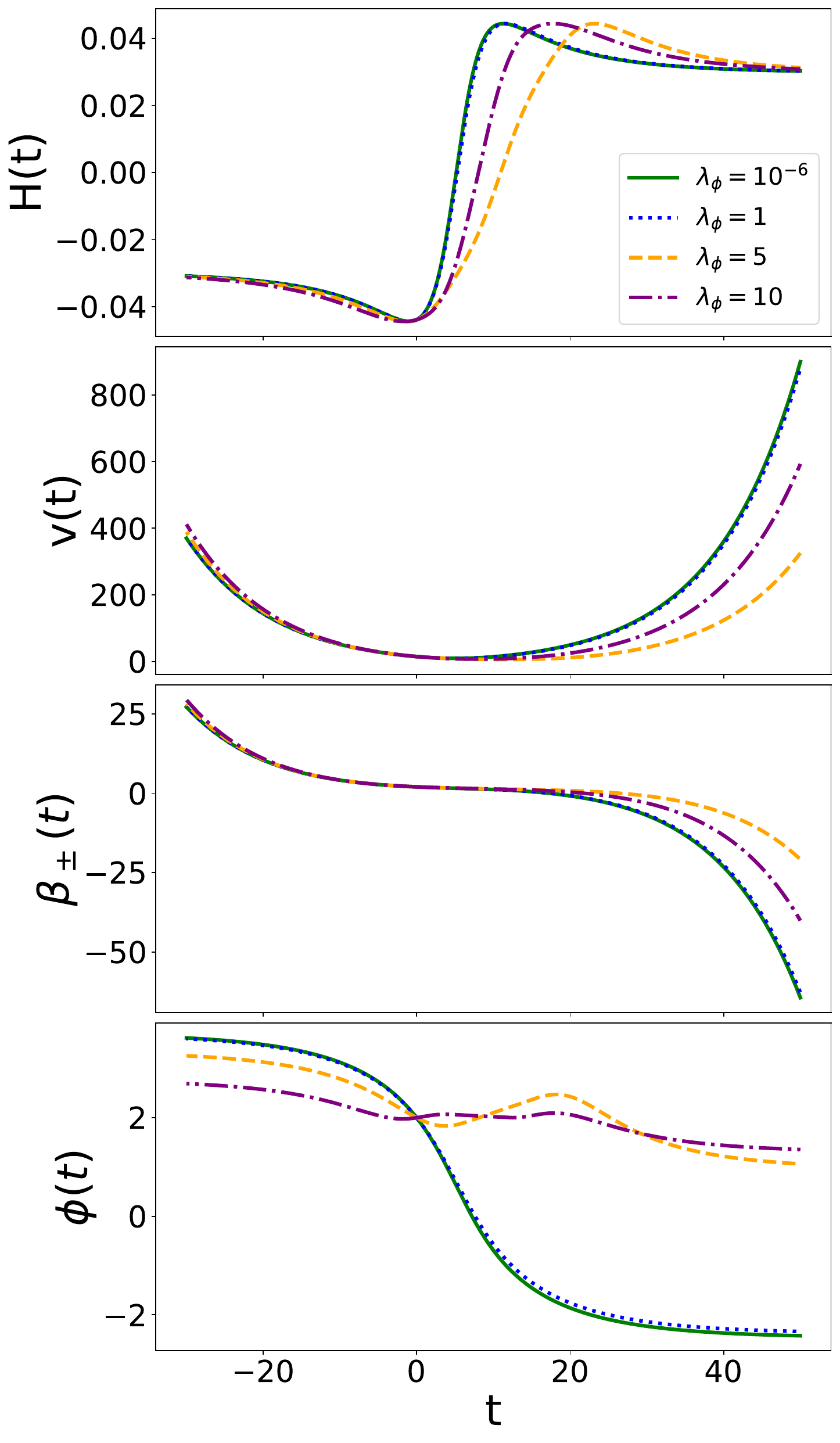}
        \caption{Varying the matter polymer scale $\lp$ ($\lv=1.2$).}
        \label{fig-all-lambda-phi}
    \end{subfigure}%
    \hfill
    \begin{subfigure}[t]{0.5\textwidth}
        \centering
        \includegraphics[scale=0.3]{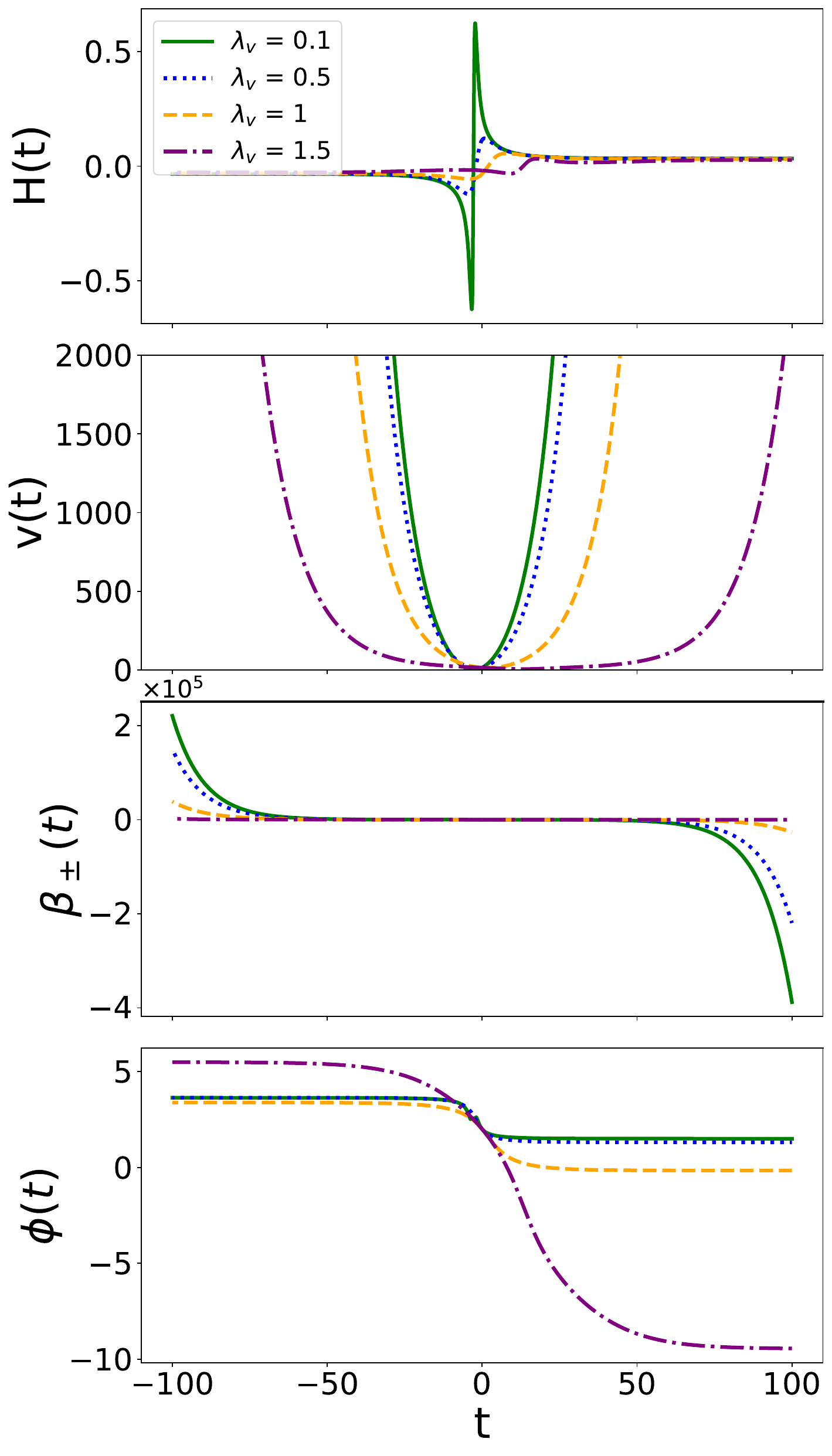}
        \caption{Varying the volume polymer scale $\lambda_v$ ($\lp=1$).}
        \label{fig-gvaryh15}
    \end{subfigure}
    \caption{Variation in the cosmological dynamics as the matter (left) and volume (right) polymer scales are varied.}
    \label{fig-varymatvol}
\end{figure}

\begin{figure}[h!]
\begin{center}
\includegraphics[scale=0.5]{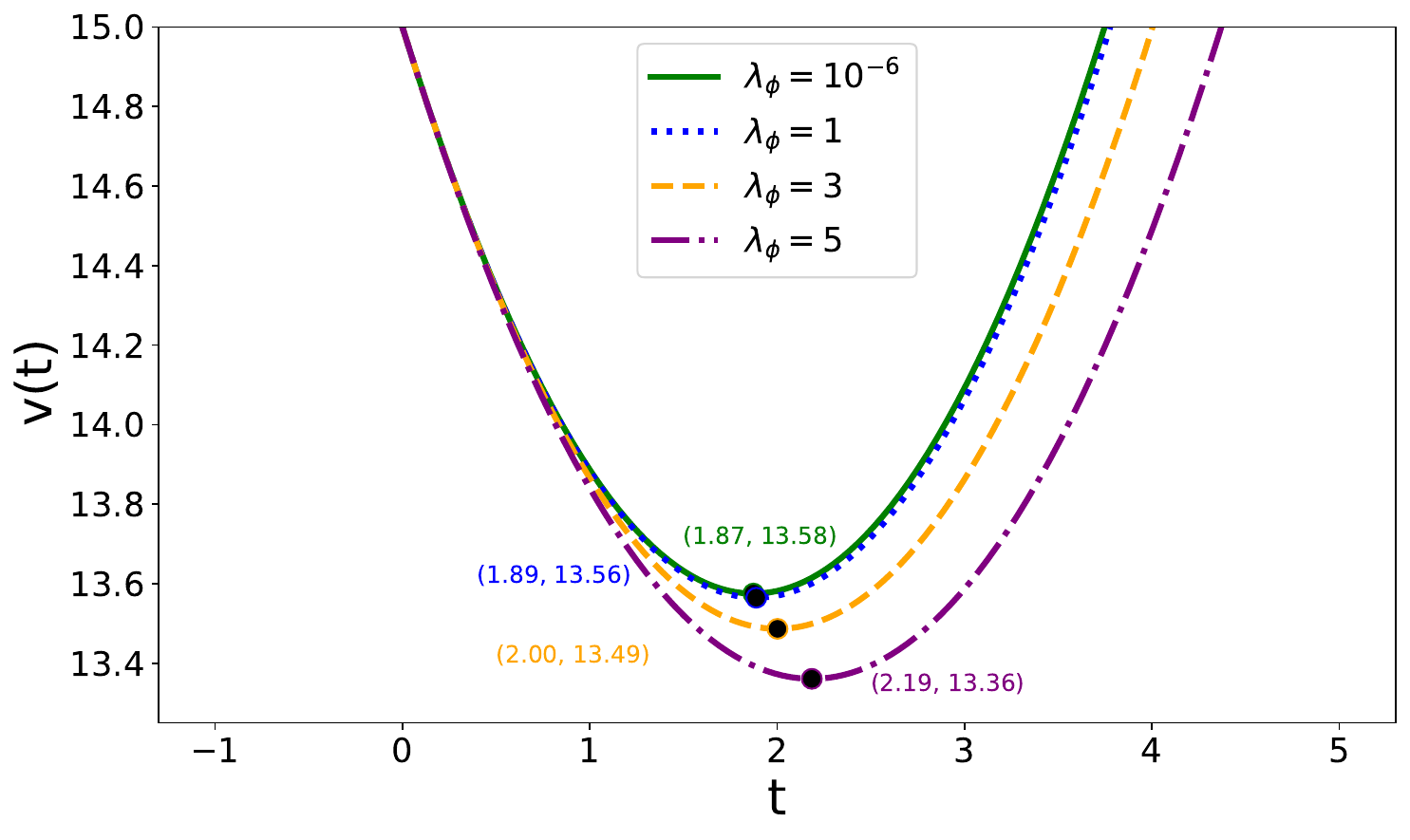}
\end{center}
\caption{\label{fig-zoom} Dependence of the bounce on the matter polymer scale $\lp$. The circles show the point of the bounce, and
the numerical values indicate the time and the minimum volume at the bounce respectively $(t_{\text{bounce}}, v_{\text{bounce}}).$}
\end{figure}

\begin{figure}[h!]
\begin{center}
\includegraphics[scale = 0.5]{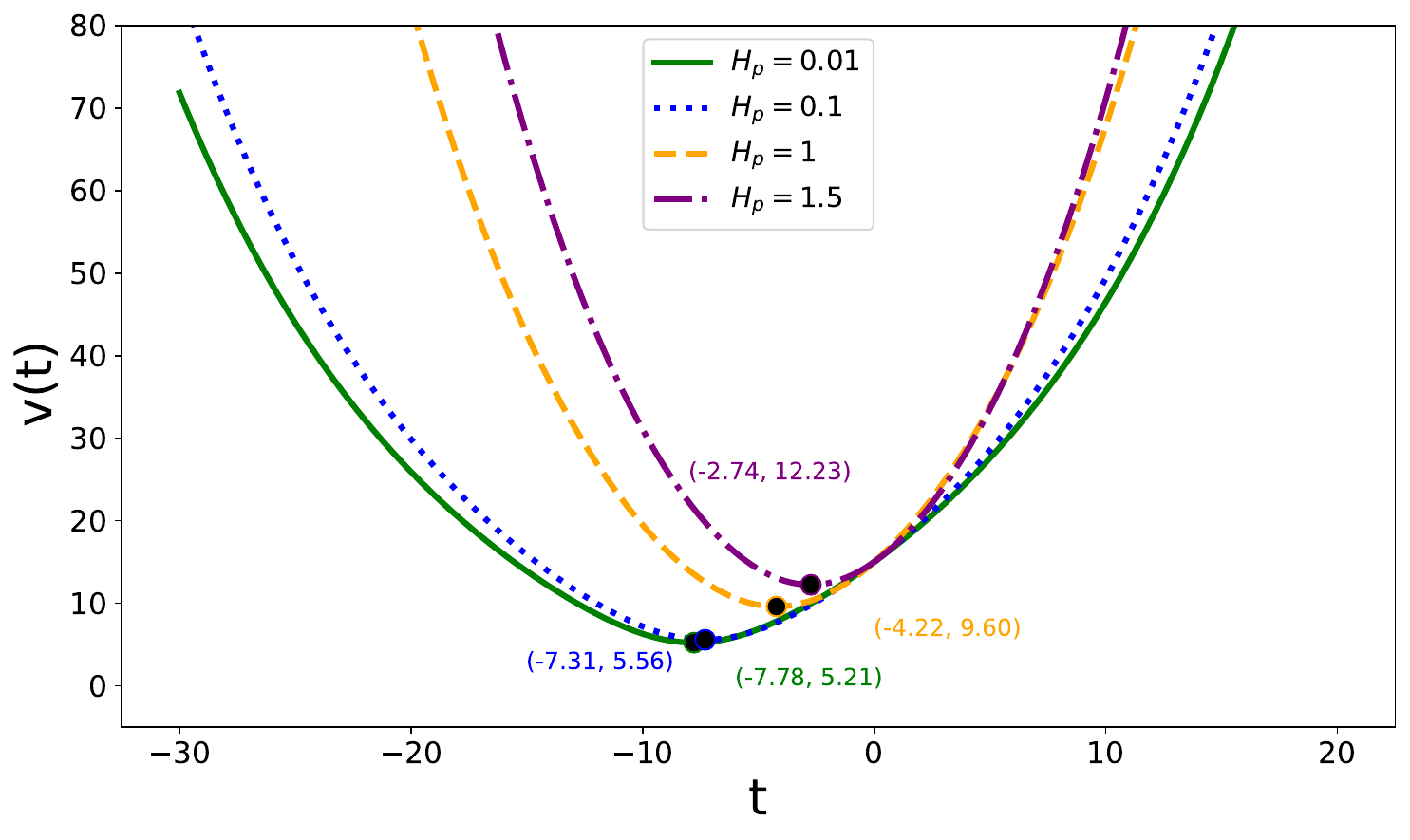}
\end{center}
\caption{\label{fig-gvaryh16} Variation in the bounce as the value of the total Hamiltonian $H_p$ is varied. The circles show the point of the bounce, and the numerical values indicate the time and the minimum volume at the bounce respectively $(t_{\text{bounce}}, v_{\text{bounce}}).$ This shows dependence on initial conditions.}
\end{figure}

Figure \ref{fig-all-lambda-phi} illustrates the effect on the dynamical behavior of the Hubble parameter, volume, anisotropies and the scalar field when the matter polymer scale ($\lp$) is varied. Figure \ref{fig-gvaryh15} shows the effects of varying the gravitational polymer scale $\lambda_v$, while keeping the matter polymer scale $\lp$ fixed (initial values were taken to be $(v,p_v, \beta_\pm, p_\pm, \phi,p_\phi)|_{t=0}=(15,1.9, 2, 1, 2, 3),$ with parameters $(\lambda_v, \lambda_\pm, \lambda_{\phi}, \sigma_v, \sigma_\pm, \sigma_\phi, \Lambda) = (1.2,1,1,3,1,1,0)$). Furthermore, we note that there is variation in the location of the quantum bounce as the matter polymer scale, and the initial conditions are varied. These are illustrated in Figures \ref{fig-zoom} and \ref{fig-gvaryh16} respectively (same initial values, with parameters $(\lambda_v, \lambda_\pm, \lambda_{\phi}, \sigma_v, \sigma_\pm, \sigma_\phi, \Lambda) = (1,1,1,1,1,1,0)$).

\subsection{Other cosmological variables}

\begin{figure}[h!]
    \centering
    \begin{subfigure}[t]{0.33\textwidth}
        \centering
        \includegraphics[width=\linewidth]{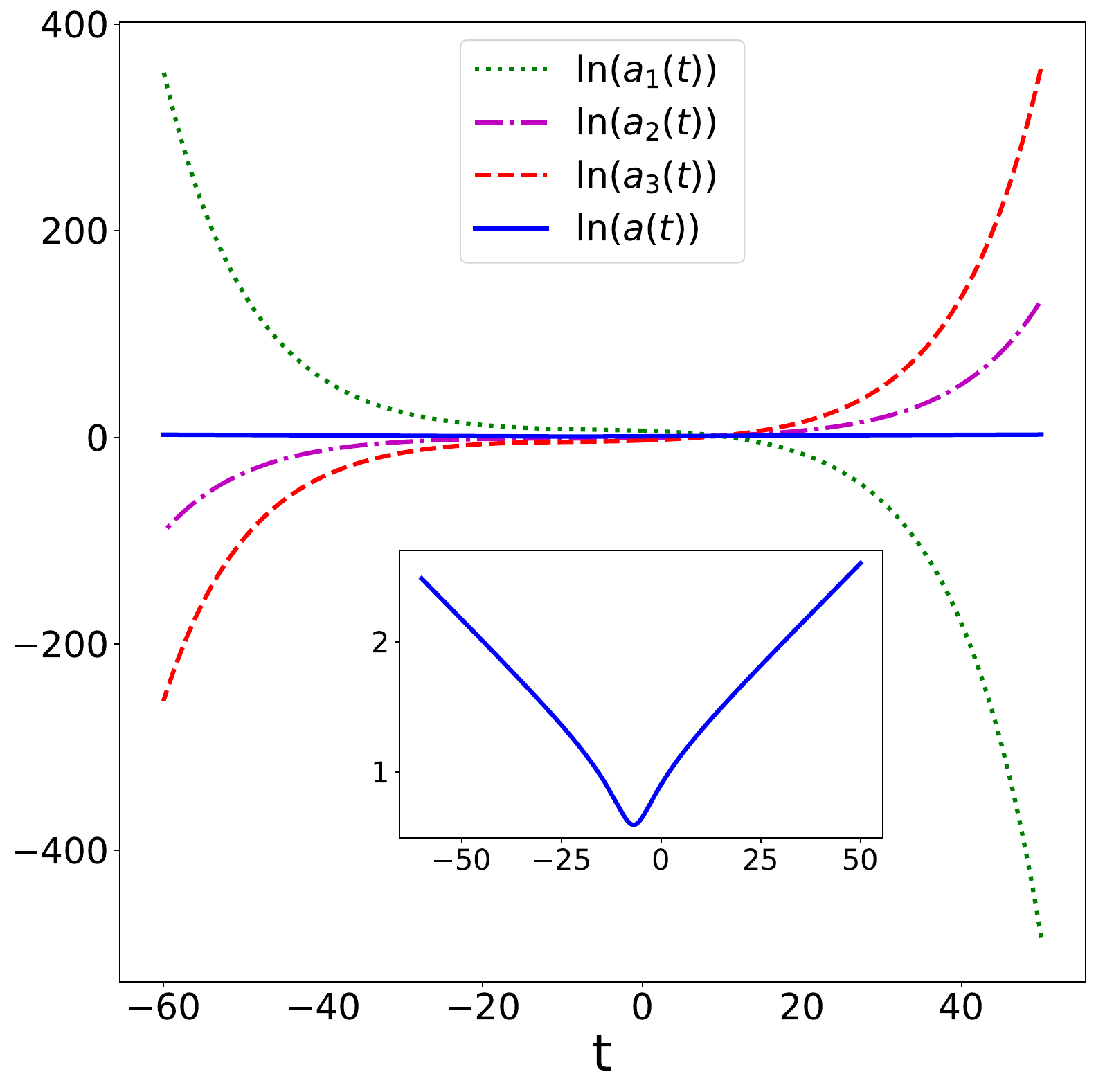}
        \label{fig-gvaryh170}
    \end{subfigure}%
     \hfill
    \begin{subfigure}[t]{0.33\textwidth}
        \centering
        \includegraphics[width=\linewidth]{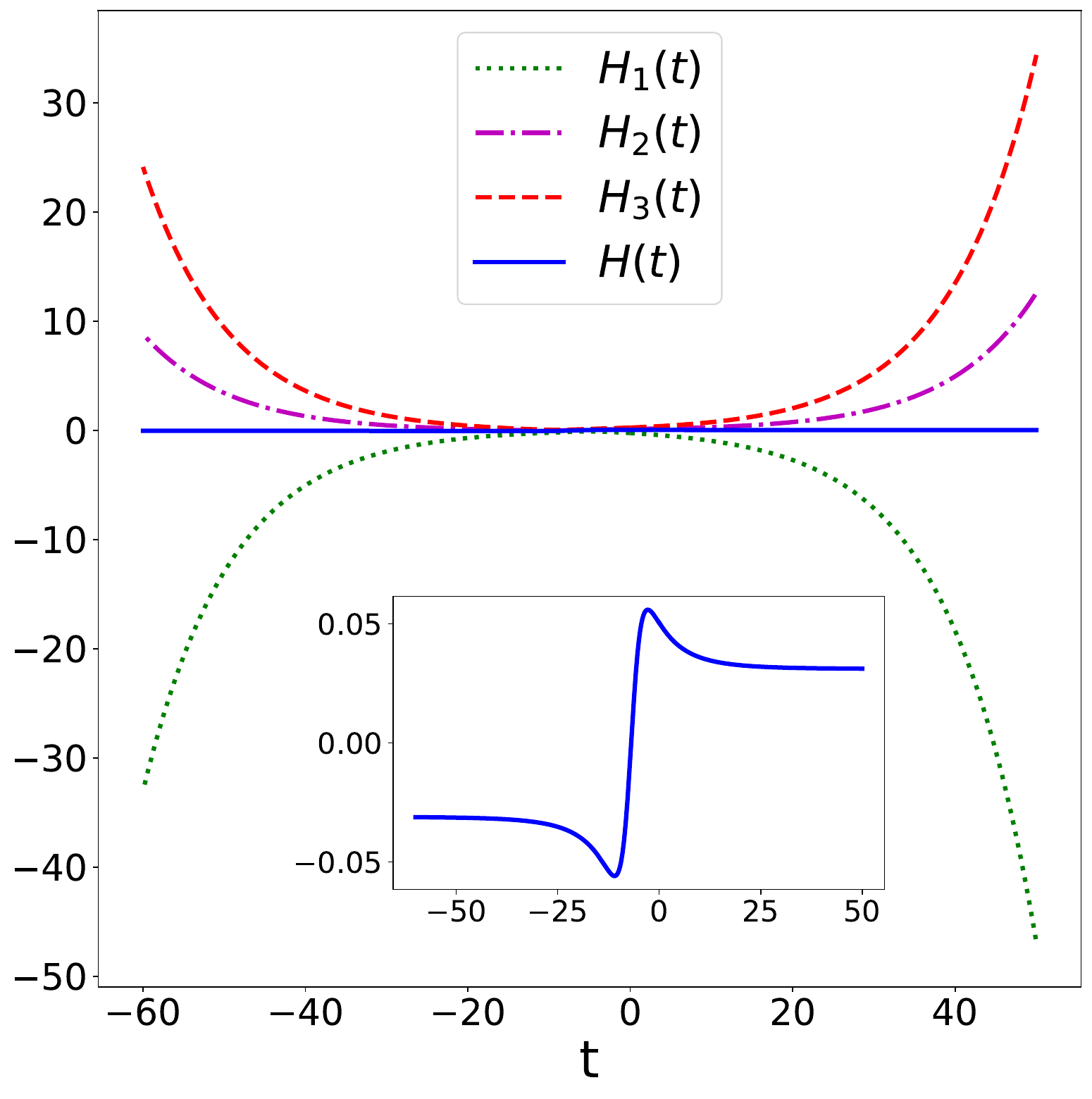}
        \label{fig-gvaryh190}
    \end{subfigure}%
     \hfill
    \begin{subfigure}[t]{0.33\textwidth}
        \centering
        \includegraphics[width=\linewidth]{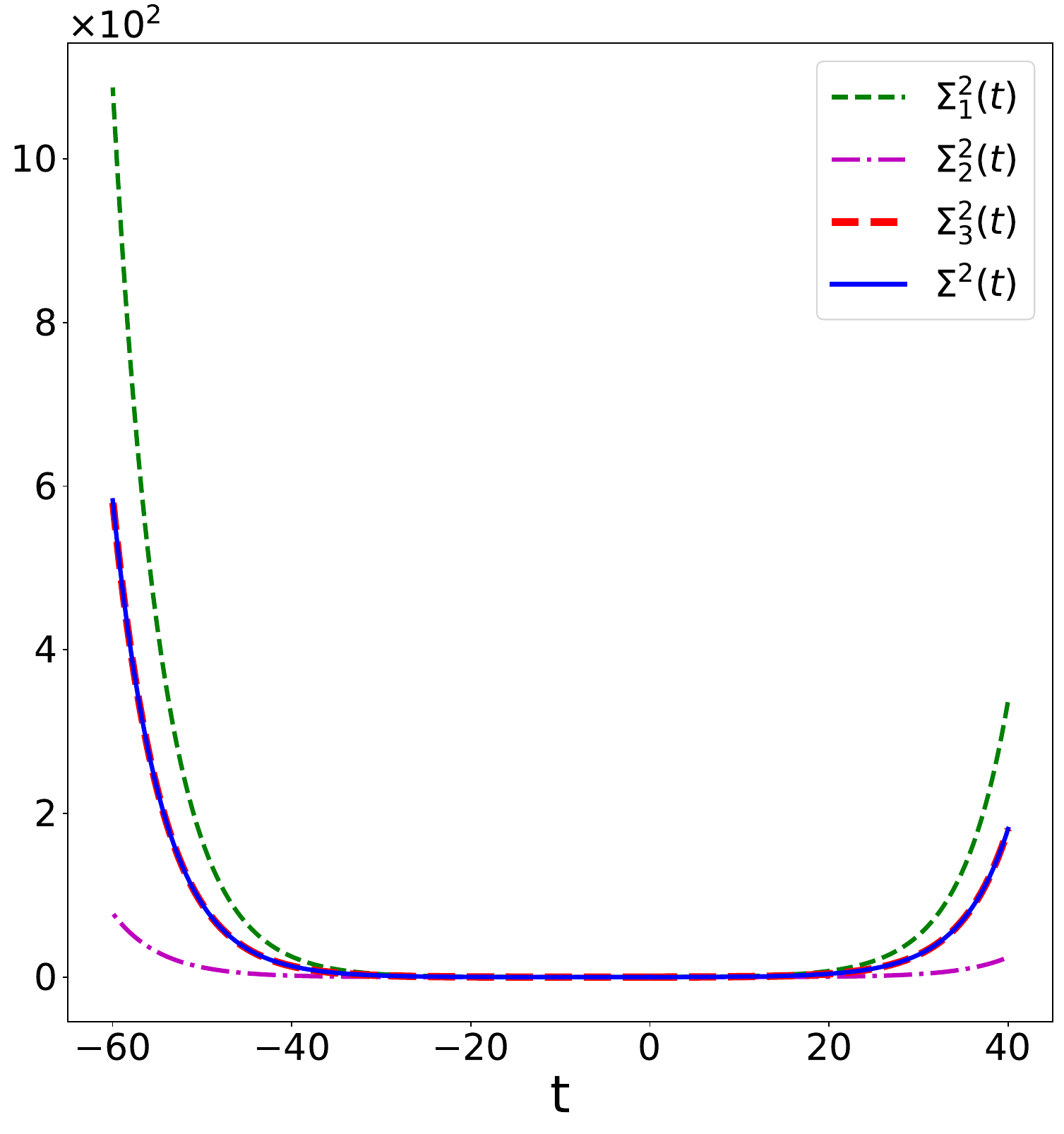}
       \label{fig-gvaryh2110} 
    \end{subfigure}
    \caption{The three directional scale factors, Hubble parameter, shears, and their corresponding means.}
    \label{fig-all-lambda-factor1}
\end{figure}

\begin{figure}[h!]
\begin{center}
\includegraphics[scale=0.3]{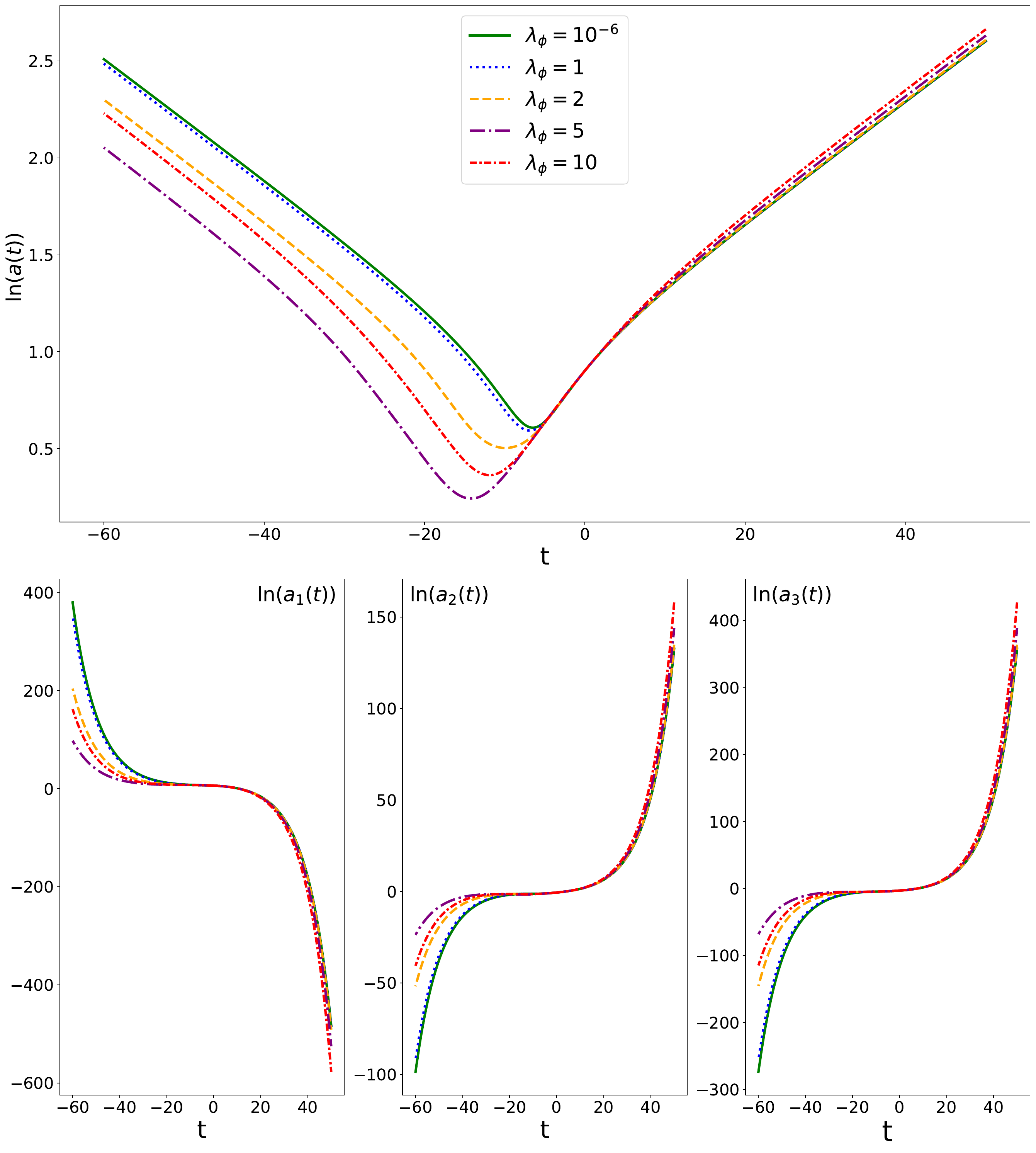}
\end{center}
\caption{\label{fig-gvaryh180} Differences in evolution of the scale factors as the matter polymer scale $\lp$ is varied. \textit{Top:} The mean scale factor. \textit{Bottom:} The three directional scale factors.}
\end{figure}

\begin{figure}[H]
\begin{center}
\includegraphics[scale=0.3]{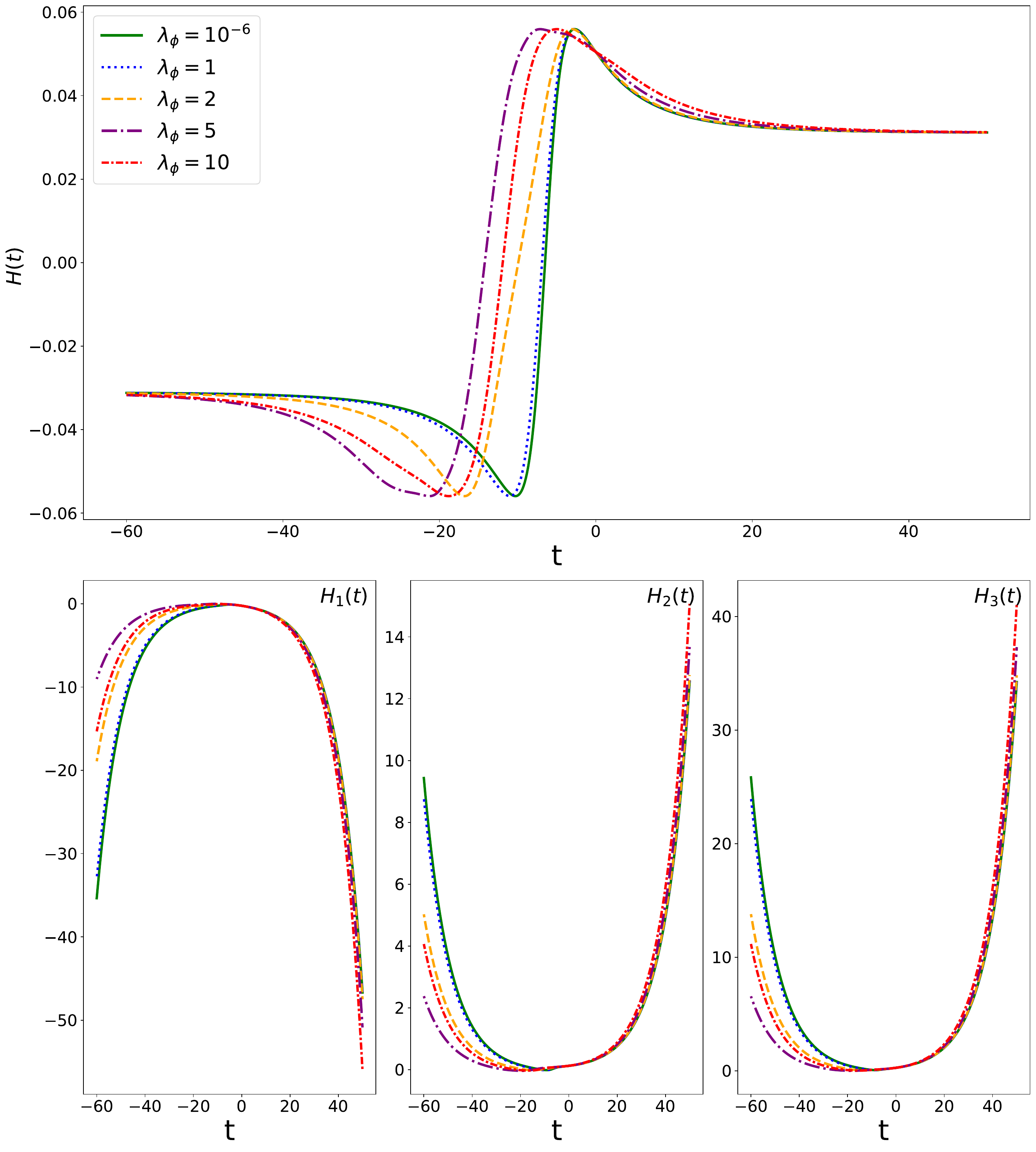}
\end{center}
\caption{\label{fig-gvaryh200} Differences in evolution of the Hubble parameters as the matter polymer scale $\lp$ is varied. \textit{Top:} The mean Hubble parameter. \textit{Bottom:} The three directional Hubble parameters. }
\end{figure}

\begin{figure}[H]
\begin{center}
\includegraphics[scale=0.3]{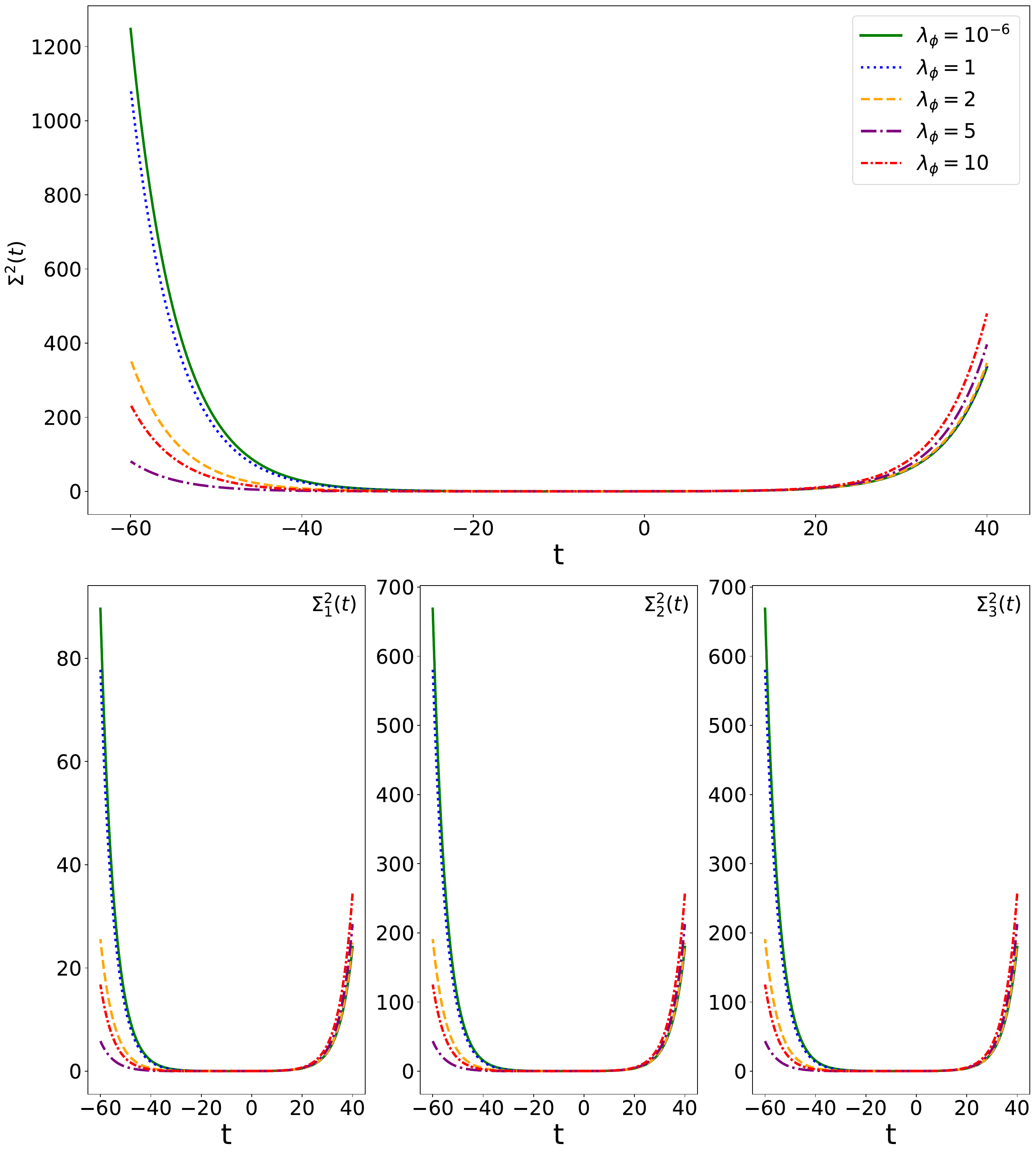}
\end{center}
\caption{\label{fig-sheer1} Differences in evolution of the shears as the matter polymer scale $\lp$ is varied. \textit{Top:} The mean shear. \textit{Bottom:} The three directional shears.}
\end{figure}

Once we have solved the full set of equations of motion, we can numerically compute the trajectories of other cosmological variables of interest including the usual scale factors (as defined in (\ref{Bianchigen})), the directional Hubble parameters (\ref{direc hubble}), and the shears (\ref{direc shear}, \ref{shear1}). A sample solution of these variables is shown in Figure \ref{fig-all-lambda-factor1}. Figures \ref{fig-gvaryh180}, \ref{fig-gvaryh200}, and \ref{fig-sheer1} show the effects of varying the matter polymer scale $\lp$ on these quantities (same initial data as before with just $p_v|_{t=0}$ changed to 0.562, and parameters $(\lambda_v, \lambda_\pm, \lambda_{\phi}, \sigma_v, \sigma_\pm, \sigma_\phi, \Lambda) = (1,1,1,3,1,1,0)$).

\subsection{Comparison}

\begin{figure}[h!]
    \centering
    \begin{subfigure}{0.33\textwidth}
        \centering
        \includegraphics[width=\linewidth]{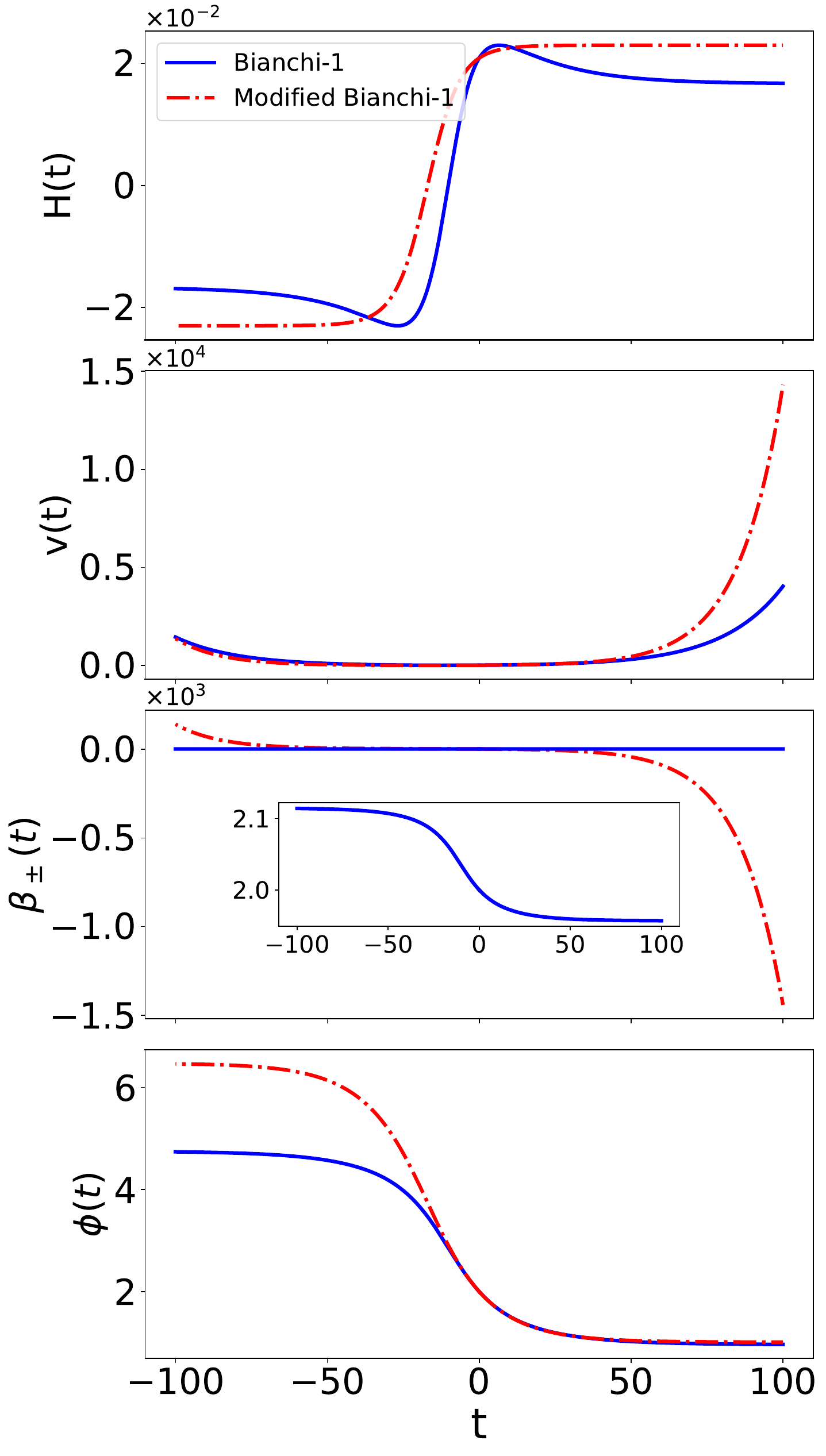}
\caption{\label{figcom1} Typical parameters.}
    \end{subfigure}%
    \hfill
    \begin{subfigure}{0.33\textwidth}
        \centering
        \includegraphics[width=\linewidth]{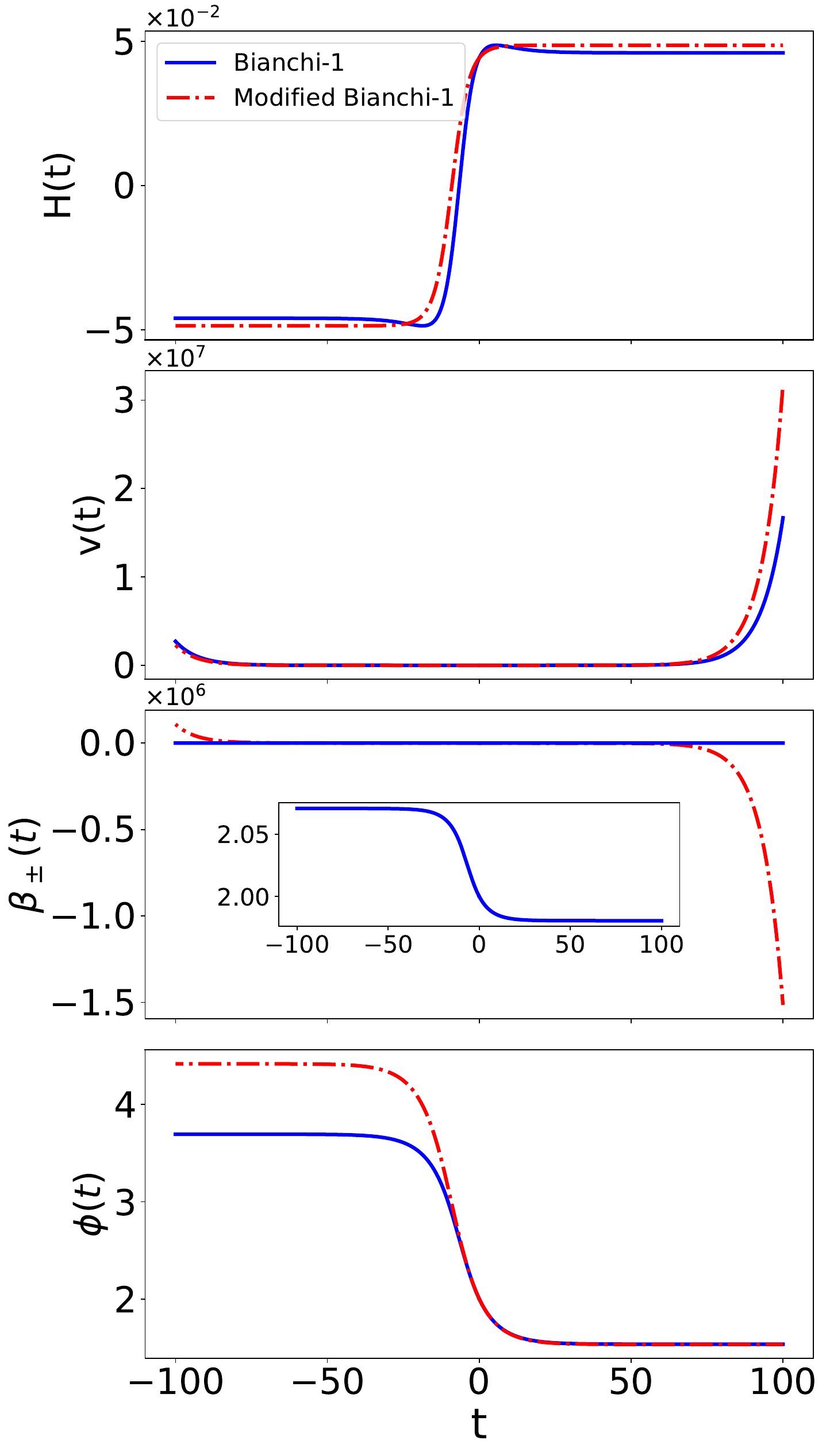}
       \caption{\label{fig-com2} $\sigma_v=2.$}
    \end{subfigure}%
    \hfill
    \begin{subfigure}{0.33\textwidth}
        \centering
        \includegraphics[width=\linewidth]{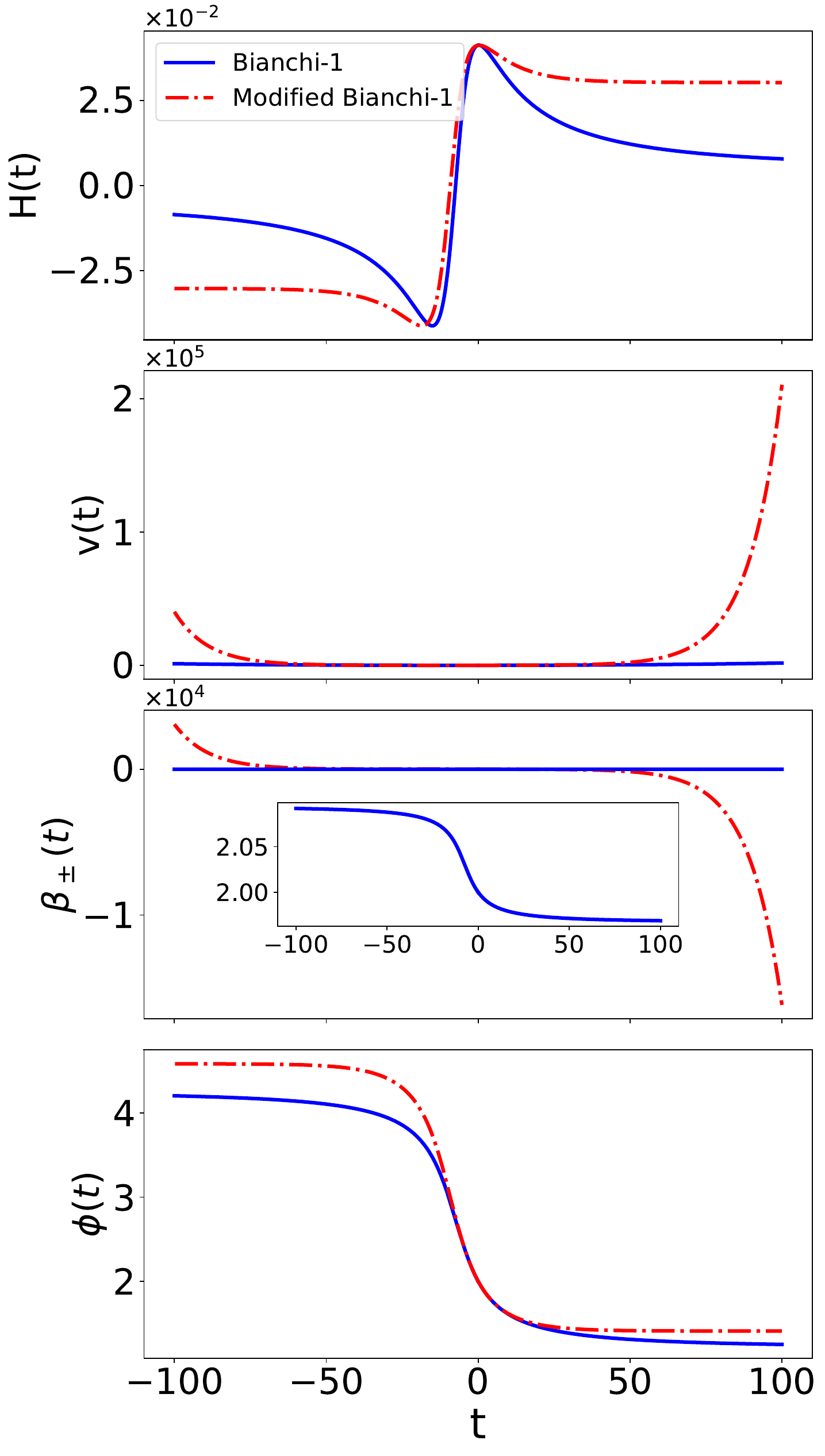}
\caption{\label{fig-com3} $\lambda_v = 0.8$.}
    \end{subfigure}
    \caption{\label{fig-comp} Comparison between the (polymerized) dynamics of the modified Bianchi-I and GR Bianchi-1 theories.}
\end{figure}

\begin{figure}[h!]
    \centering
    \begin{subfigure}{0.32\textwidth}
        \centering
        \includegraphics[width=\linewidth]{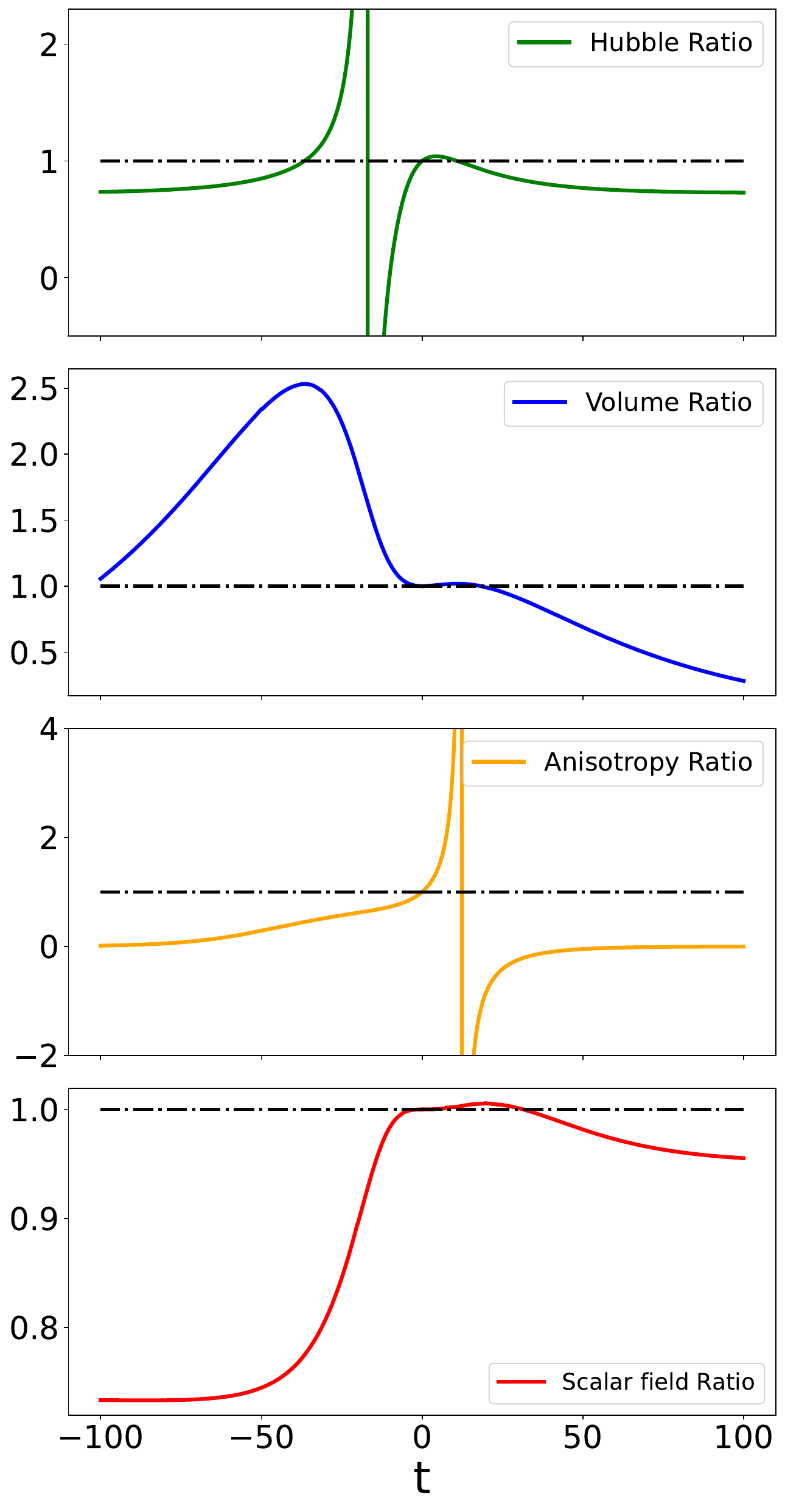}
\caption{\label{fig-comr1} Typical parameters.}
    \end{subfigure}%
    \hfill
    \begin{subfigure}{0.33\textwidth}
        \centering
        \includegraphics[width=\linewidth]{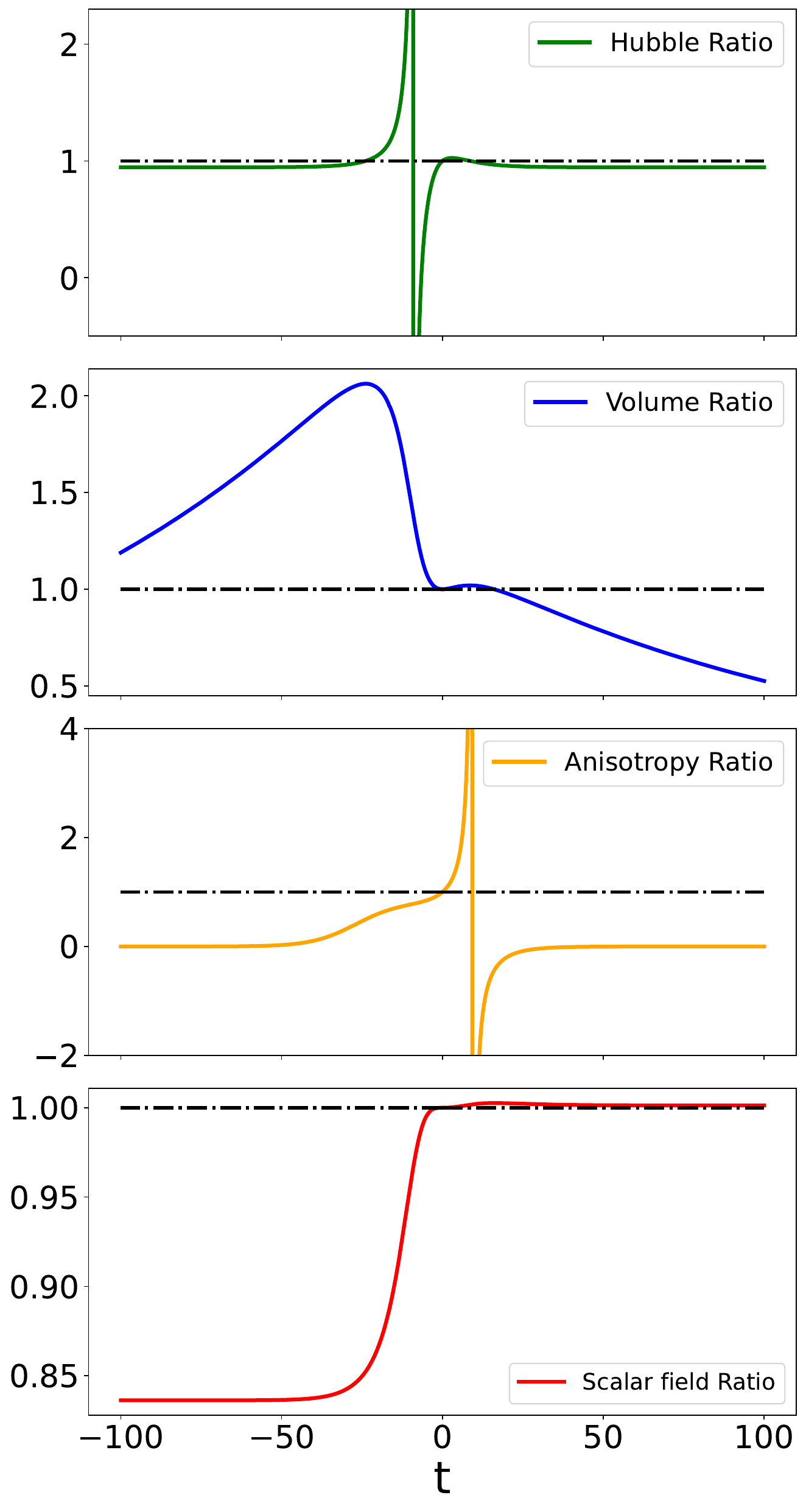}
       \caption{\label{fig-comr2} $\sigma_v=2.$}
    \end{subfigure}%
    \hfill
    \begin{subfigure}{0.34\textwidth}
        \centering
        \includegraphics[width=\linewidth]{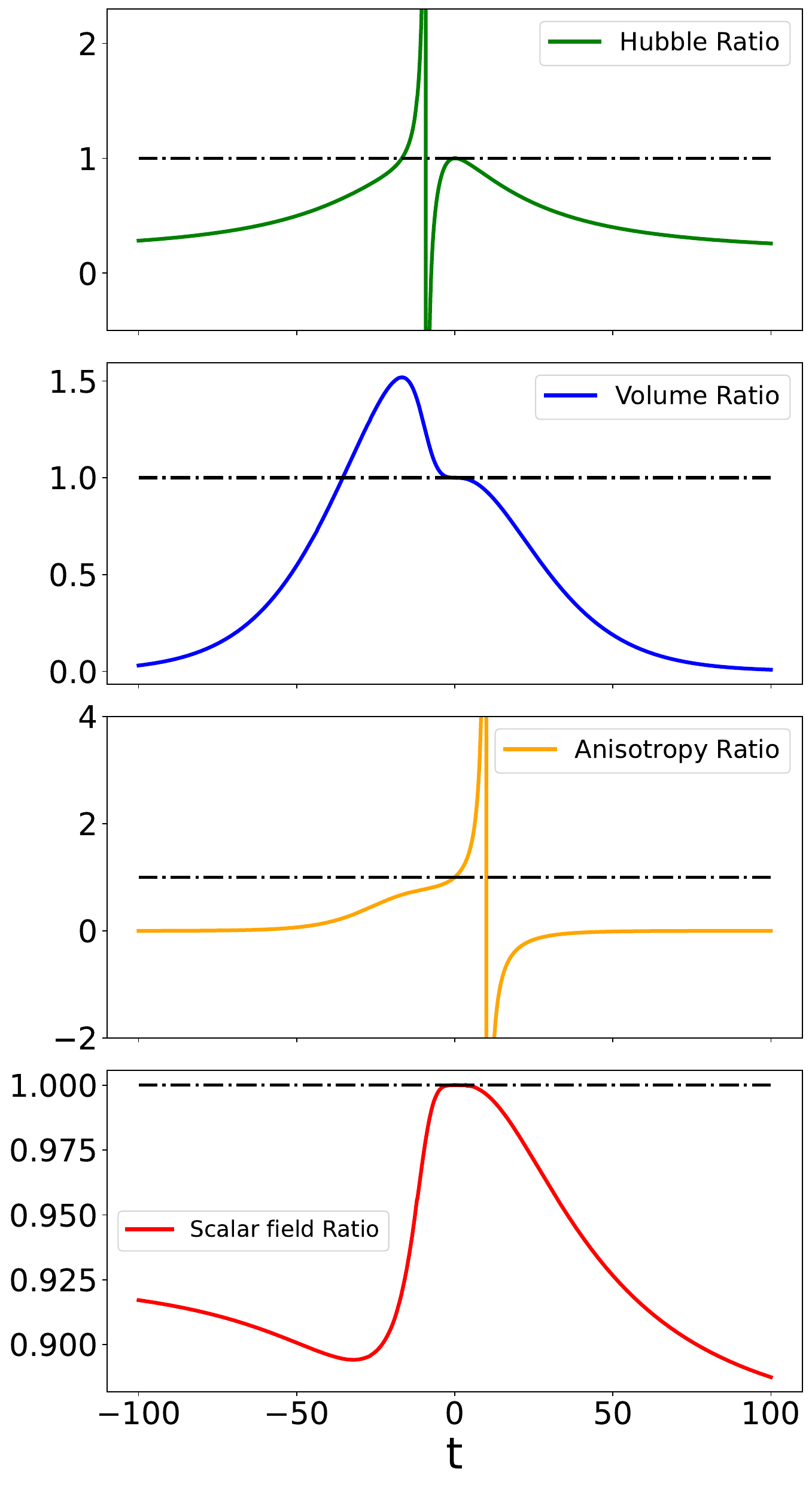}
\caption{\label{fig-comr3} $\lambda_v = 0.8$.}
    \end{subfigure}
    \caption{\label{fig-compr} Comparison between the (polymerized) dynamics of the modified Bianchi-I and GR Bianchi-1 theories (ratios of dynamical quantities). The black dashed line indicates where the ratio is unity.  Each panel has its own vertical scale. The vertical asymptotes in the Hubble (ratio) panels are where the two Hubble parameters cross zero (and similarly for the anisotropy panels).}
    \end{figure}

We now turn to a comparison of the polymerized modified Bianchi-I model presented here, and the polymerized GR Bianchi-I model of \cite{Zulfiqar:2025chv}. Note that this is a comparison between two \textit{different} theories, and therefore, requires an exhaustive study. Here, we limit ourselves to a direct numerical comparison of the solutions of the two theories for the \textit{same} set of initial conditions and parameter values (similar to how theories were compared in \cite{Hassan:2024vkj}). The results appear in Figures \ref{fig-comp} and \ref{fig-compr} (initial values are $(v,p_v, \beta_\pm, p_\pm, \phi,p_\phi)|_{t=0}=(15,1, 2, 1, 2, 1),$ with parameters $(\lambda_v, \lambda_\pm, \lambda_{\phi}, \sigma_v, \sigma_\pm, \sigma_\phi, \Lambda) = (1,1,1,1,1,1,0.07)$).

Figure \ref{fig-comp} shows the trajectories of the Hubble parameter, volume, anisotropies, and the scalar field for the two theories, and Figure \ref{fig-compr} shows their respective ratios (constructed by dividing a given dynamical quantity in the standard GR Bianchi-I theory by the corresponding quantity in the modified Bianchi-I theory -- a ratio close to unity indicates comparable dynamics). We note that while the two theories do produce dynamically different behavior, there are regimes in the evolution, as well as parameter values (especially near the quantum bounce), for which the two theories are comparable. The primary differences between the two occur at late times, where (just like the two classical theories), the anisotropies in the modified theory grow without bound while the GR ones remain bounded.

\section{Summary} \label{con}

We have presented here a cosmological model where the spacetime was chosen to be an anisotropic Bianchi-I spacetime, and the matter content was represented by a pressureless dust field and a massless scalar field. Both the gravitational and the matter fields were polymer quantized, and we analyzed the resultant effective dynamics using dust as a reference clock. This work proceeds along the program first presented in \cite{Zulfiqar:2025aef} for an FLRW metric, and later extended in \cite{Zulfiqar:2025chv} to a Bianchi-I metric, where both sectors are simultaneously polymerized.

It was noted in \cite{Zulfiqar:2025chv} that for a consistent polymerization of standard (GR) Bianchi-I, the volume sector needs to be polymerized first. This is because in GR Bianchi-I, the anisotropy momenta are densities, and hence cannot be polymerized directly. Once an effective volume background is available, these momenta can then be de-densitized, and quantization can proceed. Here, we bypassed this issue by starting from a modified theory (with the Bianchi-I metric) where the anisotropy momenta are scalars. This allowed us to polymerize all the gravitational degrees of freedom (volume and anisotropies) simultaneously.

At the classical level, the key difference between the two theories is that for standard GR, the anisotropies remain bounded as the universe expands. For the modified theory, however, the anisotropies increase with the volume of the universe. While this means that the modified theory is most likely ruled out at late times, there are regimes (especially in the very early universe), where the two predict similar dynamics. Another notable difference between the two theories is the role of the minimally coupled scalar field. In GR Bianchi-I, the scalar field is indistinguishable from the anisotropies as they both couple to volume in the same way. But for the modified theory, the scalar field couples differently than the anisotropies, and therefore, gives rise to distinct dynamics which can be differentiated.

For the (effective) quantum dynamics, several features of the polymerized modified theory remain the same as for polymerized GR Bianchi-I. In particular, the classical singularity is resolved, and the universe undergoes a bounce; the dynamics are affected by the matter polymer scale (as well as by all other polymer scales); and the location of the quantum bounce depends on the matter polymer scale, as well as the initial conditions.

There are, however, substantial differences as well between the two theories. The most notable among them is that the anisotropies for the modified theory grow at late times, which causes the shear scalar to grow as well. This difference can also be seen in the dynamics of the three scale factors, which increase much faster than for the GR theory, as well as in the directional Hubble parameters, which also increase instead of remaining bounded (the mean Hubble parameter for both theories remains bounded). Furthermore, the directional scale factors also exhibit separate behavior in the pre-bounce vs the post-bounce phase. Despite these differences, we found that there are parameter values, and regimes, for which the two predict similar dynamics. 

The overall goal of this study was to explore alternate polymerization possibilities for the Bianchi-I metric. We showed that it is indeed possible, albeit with a modified theory of gravity. While this modified theory predicts large late-time anisotropies, the dynamics in the early universe are similar to GR. It will be interesting to further investigate what other (simple) possibilities might exist for polymerizations of Bianchi-I, and what other testable predictions can this modified theory produce for the early universe. 

\acknowledgments
We would like to thank M. Shoaib Ali Jamshaid for assistance with part of an earlier calculation. SMH would also like to thank Dr. Rizwan Khalid whose suggestion led to this work. This project was supported by the Higher Education Commission (HEC) of Pakistan through NRPU grant No. 20-15435.

\bibliography{biblography}

\end{document}